\documentclass[preprint,authoryear,12pt]{elsarticle}

\usepackage{amsmath,amssymb}        
\usepackage{graphicx}               
\usepackage{bm}                     
\usepackage[utf8]{inputenc}
\usepackage[T1]{fontenc}
\usepackage{mathptmx}

\usepackage{booktabs}
\usepackage{siunitx}

\usepackage[section]{placeins} 
\usepackage{xcolor}

\journal{}

\begin{document}

\begin{frontmatter}

\title{A Lumped-Element Middle-Ear and Cochlear Model of Middle-Ear Muscle Reflex Dynamics}

\author[ugent]{Morgan Thienpont\corref{cor1}}  
\ead{morgan.thienpont@ugent.be}               
\author[ugent]{F. Deloche}
\author[ugent]{P. Devolder}
\author[ugent]{S. Verhulst}

\cortext[cor1]{Corresponding author}   

\address[ugent]{Hearing Technology @ WAVES Team, Department of Information Technology, Ghent University, Ghent, Belgium}

\begin{abstract}
The middle-ear muscle reflex (MEMR) contributes to auditory processing and protection, yet its mechanics, dynamics, and impairments remain incompletely understood. To close the gap between MEMR observations and its generators, this study presents an integrated computational framework that extends a one-dimensional transmission-line model of the cochlear mechanics and auditory nerve with a lumped-element middle-ear model to simulate and investigate MEMR dynamics. The MEMR-induced change in stapes--cochlear stiffness was calibrated against MEMR-induced changes in ear-canal pressure, modeled for a probe source matched to the ear canal, and coupled to low-spontaneous-rate auditory-nerve-fiber activity to simulate stapedial contraction. The resulting dynamic coupling between auditory-nerve activity and middle-ear impedance reproduces the reported MEMR onset delay, the faster reflex at higher levels and level-dependent changes in ear-canal pressure. At high levels, the maximum MEMR is reached earlier than reported. The model further predicts how sensorineural hearing loss profiles, including outer hair cell damage and synaptopathy, affect MEMR thresholds and growth functions. The time-domain framework thus provides a practical tool for studying MEMR mechanisms across stimulation paradigms, in both normal and impaired hearing. \end{abstract}

\end{frontmatter}
\clearpage
\section{Introduction}
The middle-ear muscle reflex (MEMR), also known as the stapedial or acoustic reflex, provides a dynamic efferent feedback mechanism. The MEMR is mediated by a brainstem reflex pathway that connects the cochlea to the middle-ear (ME) musculature. Acoustic stimulation is transduced by the inner hair cells (IHCs) and conveyed through the auditory nerve (AN) to the cochlear nucleus (CN) and superior olivary complex, from which neural projections reach the facial motor neurons \citep{Mukerji2010}. Efferent fibers subsequently travel through the facial nerve to innervate the stapedius muscle. Its bilateral contraction increases the stiffness of the ossicular chain (OC), alters ME impedance ($Z_{ME}$), and predominantly reduces low-frequency sound transmission to the cochlea \citep{Liden1964StapediusSpeech}. Although the principal structures involved in this pathway are known, its exact neural circuitry remains incompletely understood \citep{Mukerji2010}.

Early hypotheses of the MEMR function include protection of the auditory system against intense sounds \citep{Silman1984AcousticReflex}, as the reflex is activated by moderate-to-intense acoustic stimuli \citep{Trevino2023MEMR}. However, its onset latency of about 10~ms and its build-up over 100~ms or more \citep{Moller1961, Liden1964StapediusSpeech} limit this protection for sudden, impulsive sounds. An alternative hypothesis is based on the asymmetry of auditory masking: low-frequency tones mask high-frequency tones much more than the reverse, so selectively reducing low-frequency transmission should improve the perception of high-frequency sounds \citep{Liden1964StapediusSpeech}. Accordingly, speech recognition tests suggest that the MEMR may partially protect speech perception against low-frequency background noise at moderate levels, but also that this benefit diminishes or disappears at high levels \citep{Aiken2013AcousticStapedius}.

More recently, there has been a growing interest in the MEMR as a marker for cochlear synaptopathy (CS) \citep{Mepani2020MEMR,wojtczakweak2017}. CS is an early form of sensorineural hearing loss (SNHL) and precedes IHC and outer hair cell (OHC) loss in the progression of hearing loss caused by noise exposure \citep{Kujawa2009}, aging \citep{Sergeyenko2013}, or ototoxicity \citep{Bourien2014,Shaheen2015}.  First, CS seems to disproportionately affect auditory nerve fibers (ANFs) with high thresholds and low spontaneous rates (LSR) \citep{bharadwajcrossspeciesnodate, bramhallmission2019, Furman2013}. Second, there is indirect evidence that the MEMR places greater weight on LSR fibers, and that their combined response predominantly drives the reflex \citep{bharadwajcrossspeciesnodate}. The MEMR is typically measured as the change in ear-canal (EC) pressure, or in wideband reflectance or absorbance, of a probe stimulus when an elicitor is presented \citep{Keefe2016, Mepani2020MEMR}. This measured change, however, also depends on OHC function and on the ME itself, so a reduced MEMR alone does not identify CS.

A computational MEMR model that couples a cochlear and AN model with an ME model could help to separate these contributions and test the physiological origins of the MEMR. Such a framework could provide a means to infer the integrity of LSR fibers from MEMR measurements and, if it captures the temporal and spectral features of the reflex, assist in the development of compensation strategies for individuals with a dysfunctional MEMR. Simplified MEMR mechanisms have previously been incorporated into auditory-periphery models by introducing level-dependent changes in sound transmission to the stapes \citep{Meddis}. While useful for capturing the overall attenuating effect of the reflex, such approaches do not explicitly describe the frequency-dependent mechanical changes in the ME, nor do they integrate the reflex within a detailed ME circuit model.

In this work, we present an MEMR model in which simulated LSR activity drives a physical ME parameter in the time domain. We combine empirical measurements with an existing lumped-element ME model and a cochlear mechanics framework. The ME model of \citet{OConnorPuria2008MiddleEarModelParams} is used to estimate the effect of stapedius contraction by fitting the parameter representing stapes--cochlear stiffness to measured MEMR-induced changes in EC pressure. This ME model is then integrated into a nonlinear time-domain cochlear mechanics and AN model \citep{verhulstcomputational2018}, and a dynamic feedback loop drives the MEMR based on the AN response. We evaluate the integrated model in terms of level-dependent EC pressure changes, the onset and build-up of the reflex, and basilar-membrane responses. Finally, we simulate how the MEMR is affected by SNHL by including CS and OHC damage. 

\section{Methods}
\subsection{Cochlear and AN model}\label{subsec:coch_AN}
\subsubsection{Cochlea}
We start from a transmission-line (TL) representation of cochlear mechanics that simulates the propagation of the cochlear traveling wave along the basilar membrane (BM). To this end, the BM is divided into cochlear sections, each corresponding to one characteristic frequency (CF). The input stimulus corresponds to the stimulus pressure at the stapes. The adopted TL model is a time-domain implementation of Zweig's description of the cochlear admittance \citep{zweigfinding1991}, which is based on the principle of local scaling symmetry. The time-domain solution implemented is based on \cite{altoetransmission2014} and cochlear tapering is implemented to yield a resistive cochlear input impedance \citep{verhulstnonlinear2012, verhulstcomputational2018}. The TL impedances are given by: 
\begin{equation}
Z_{s_{n}}(s) = \omega_{n} M_{s0} s
\label{eq:1}
\end{equation}
\begin{equation}
\frac{1}{Z_{p_n}}(s) = Y_{p_{n}}(s) = s \left[\omega_n M_{p_{0}} (s^2 + \delta_n s + 1 + \rho_n e^{-\mu_n s})\right]^{-1}
\label{eq:2}
\end{equation}
Subscripts \( s \) and \( p \) denote serial and shunt (parallel) parameters, respectively. In particular, $Z_{s_{n}}$ represents the series impedance and $Y_{p_{n}}$ represents the shunt admittance. \( n \) is the index of the corresponding cochlear section, of which there are 1000 in this version of the model. The IHC and AN responses are computed at 401 of these sections, with CFs between approximately 112~Hz and 12~kHz ($N_{\mathrm{CF}} = 401$). All parameter values of the cochlear, IHC and AN stages are listed in Tables~\ref{table:coch_params} and~\ref{table:ihc_an_params} (Appendix~\ref{app:coch_params}). 
\\

The variable \( s = i\omega/\omega_c \) is the angular frequency normalized by the cochlear section's CF. The parameters \( \delta \), \( \rho \), and \( \mu \) correspond to damping, stiffness, and delay, respectively, and are determined by the cochlear filter's primary double pole \( \alpha^* \) by the following formulae \citep{Shera20012}: 
\setlength{\abovedisplayskip}{2pt}
\setlength{\belowdisplayskip}{2pt}

\noindent
\begin{minipage}{.5\textwidth}
\begin{equation}
    \delta = 2 (\alpha^* - a)
    \label{eq:3}
\end{equation}
\end{minipage}%
\begin{minipage}{.5\textwidth}
\begin{equation}
    \mu = \frac{1}{2\pi a}
    \label{eq:4}
\end{equation}
\end{minipage}

\noindent
\begin{minipage}{.5\textwidth}
\begin{equation}
    \rho = 2a \sqrt{1 - \left(\delta / 2\right)^2} \, e^{-\alpha^*/a}
    \label{eq:5}
\end{equation}
\end{minipage}%
\begin{minipage}{.5\textwidth}
\begin{equation}
    a = c^{-1} \left( \alpha^* + \sqrt{\alpha^{*2} + c (1 - \alpha^{*2})} \right)
    \label{eq:6}
\end{equation}
\end{minipage}
with constant $c = 120.9$.\\

The exponential term is a feedback term, added to keep the system stable despite the negative damping required for low-level stimuli \citep{zweigfinding1991}. The double pole \( \alpha^* \) defines the shape of the cochlear filters. Parameters \( M_{s0} \) and \( M_{p0} \) are the longitudinal acoustic masses for the cochlear fluids and the transverse BM admittance, respectively. Zweig's TL linear equations are  extended to a nonlinear version by dynamically shifting the double-pole \( \alpha^* \) horizontally in the \( s \)-plane \citep{Shera20012}. OHC damage can be modeled by changing the starting pole \( \alpha^* \), which reduces the OHC gain at low levels. This corresponds to an audiogram threshold change or hearing loss (HL). The precise dynamics of the cochlear micromechanics associated with nonlinearities are beyond our scope here but can be found in earlier model descriptions \citep{Shera2010, verhulstcomputational2018}. 
\\

\begin{figure}[h!]
  \centering
  \includegraphics[scale=0.4]{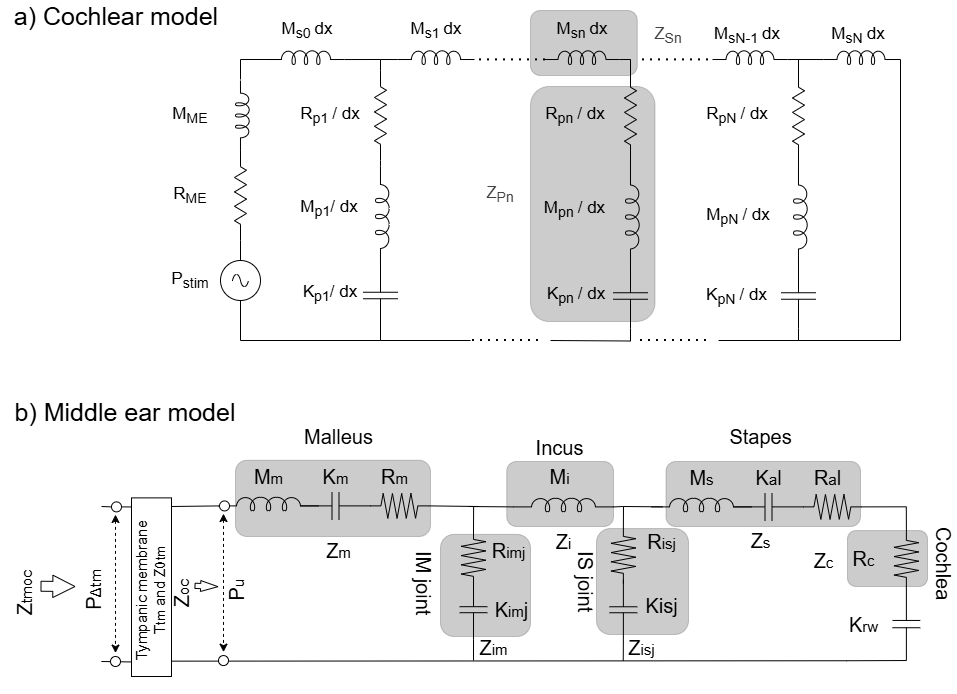}
  \caption{a) Circuit of the 1-D TL model \citep{verhulstcomputational2018}. Acoustic masses ($M_{s0} $) represent the longitudinal coupling of cochlear fluids. The transverse BM impedances consist of an acoustic resistance $R_{pn}$, mass $M_ {pn}$, and stiffness $K_{pn}$ connected in series. The TL is divided into $N$ cochlear sections, each corresponding to a CF. The first branch consists of the stimulus pressure $P_{stim}$, representing the pressure at the stapes, in series with an ME resistance ($R_{ME}$) and mass ($M_{ME}$). 
  b) Acoustic O'Connor and Puria (2008) ME model. The purely acoustic circuit is a transformed representation of the original combined mechanical–acoustic system. Key variables include tympanic membrane (TM) impedance ($Z_{\mathrm{tmoc}}$), ossicular-chain elements ($Z_{\mathrm{m}}$, $Z_{\mathrm{i}}$, $Z_{\mathrm{s}}$, $Z_{\mathrm{imj}}$, $Z_{\mathrm{isj}}$), and cochlear load ($Z_{\mathrm{c}}$). Mass ($M$), stiffness ($K$), and resistance ($R$) components describe each subelement, with geometric scaling by the TM area ($A_{\mathrm{tm}}$), stapes footplate area ($A_{\mathrm{fp}}$), and incus--malleus lever ratio (NLR).  Original and transformed parameters are listed in Table~\ref{table:puria_param}.}
  \label{fig:TL_model}
\end{figure}

Figure~\ref{fig:TL_model}a visualizes the acoustic circuit of the cochlear TL model. Here, ME mechanics are simplified by first applying a first-order Butterworth band-pass filter (cut-off frequencies 0.6--4~kHz) to the pressure stimulus. Afterwards, this filtered signal ($P_{stim}$ in Figure~\ref{fig:TL_model}a) is applied as a pressure source, followed by the ME resistance ($R_{ME}$) and a `dummy' ME mass ($M_{ME}$). $M_{ME}$ is set to $1 kg/m^3$. To minimize reflections, $R_{ME}$ equals the low-frequency cochlear input impedance, which approximates the characteristic impedance at the base, $Z_0 = \sqrt{\omega_{c0}^2 M^s_0 M^p_0}$ \citep{puria1991parametric, verhulstcomputational2018}. Note that $R_{ME}$ refers to the ME resistance in the  \emph{cochlear model} and is different from the resistances later defined in the \emph{ME model}. 
\\

\subsubsection{IHC transduction and ANFs}
 The velocity of the BM drives the IHC response, simulated by the biophysical model developed by \cite{altoe2018effect}. The BM velocity ($v_{BM} [m/s]$) is translated into IHC cilia deflection ($d_{IHCcilia} [m] $) by multiplying the velocity with the $d_{IHCcilia}/v_{BM}$ parameter. This parameter is chosen such that the IHC cilia deflection is brought into realistic biophysical operating ranges for the IHC transduction stage.
\\

The AN synapses are modeled as a combined model of the driven neurotransmitter exocytosis rate and a three-store diffusion model that simulates the kinetics of neurotransmitters at the synapse \citep{altoe2018effect}. The IHC receptor potential ($V_{\mathrm{IHC}}$) controls the exocytosis rate ($k$) through a Boltzmann nonlinearity with second-order activation kinetics, which mimics the activation of the synaptic Ca$^{2+}$ currents that drive exocytosis \citep{Beutner2001}:
\begin{equation}
    n_{\infty} = \left(1 + e^{-\frac{V_{\mathrm{IHC}} - V_{0.5}}{s}}\right)^{-1/2},
    \label{eq:an_ninf}
\end{equation}
\begin{equation}
    n + \tau_{\mathrm{Ca}}\frac{dn}{dt} = n_{\infty},
    \label{eq:an_n}
\end{equation}
\begin{equation}
    k(t) = k_{\mathrm{max}}\, n^{2}.
    \label{eq:an_k}
\end{equation}
Here, $s = 1.5$~mV is the voltage sensitivity, $\tau_{\mathrm{Ca}} = 0.2$~ms the activation time constant \citep{JohnsonMarcotti2008}, and $k_{\mathrm{max}}$ the peak exocytosis rate, which equals 800, 1000 and 3000~spikes/s for LSR, medium-spontaneous-rate (MSR) and high-spontaneous-rate (HSR) fibers, respectively. The half-activation potential $V_{0.5}$ differs between fiber types and follows from $k_{\mathrm{max}}$ and the spontaneous exocytosis rate $k_{\mathrm{SR}}$:
\begin{equation}
    V_{0.5,\mathrm{SR}} = \log\!\left(\frac{k_{\mathrm{max}} - k_{\mathrm{SR}}}{k_{\mathrm{SR}}}\right) s + V_{\mathrm{rest}},
    \label{eq:an_v05}
\end{equation}
with $V_{\mathrm{rest}}$ the IHC resting potential. The exocytosis rate then drives a three-store diffusion model of AN adaptation \citep{Westerman1988}, written in a notation similar to that of \citet{Meddis1986}:
\begin{equation}
\begin{aligned}
    y(t) &= q(t)\,k(t), \\
    \frac{dq}{dt} &= r(t) - y(t), \\
    r(t) &= \alpha_{\mathrm{q}}\left(\frac{l(t)}{N_{\mathrm{RP}}} - \frac{q(t)}{N_{\mathrm{RRP}}}\right), \\
    \frac{dl}{dt} &= \alpha_{\mathrm{l}}\left(1 - \frac{l(t)}{N_{\mathrm{RP}}}\right).
\end{aligned}
\label{eq:an_pools}
\end{equation}
Here, $q$ and $l$ are the numbers of vesicles in the ready-releasable pool (RRP) and the reserve pool (RP), with maximum sizes $N_{\mathrm{RRP}} = 14$ and $N_{\mathrm{RP}} = 60$~vesicles, and $\alpha_{\mathrm{q}} = 700$ and $\alpha_{\mathrm{l}} = 220$~vesicles/s are their maximal replenishment rates \citep{Meyer2009, Pangrsic2010}. The release rate $y$ is the effective exocytosis rate, so that the probability that a vesicle is released within one time step $\Delta t = 1/f_s$ is $P_{\mathrm{Rel}}(t) = y(t)\,\Delta t$. Refractoriness is included as described by \citet{Peterson2014}:
\begin{equation}
    P_{\mathrm{Firing}}(t) = P_{\mathrm{Rel}}(t) - \int_{t-t_a}^{t} P_{\mathrm{Firing}}(\tau)\,d\tau - \int_{-\infty}^{t-t_a} P_{\mathrm{Firing}}(\tau)\,e^{-\tau/t_a}\,d\tau,
    \label{eq:an_refr}
\end{equation}
where $t_a = 0.6$~ms sets both the absolute and the relative refractory time constant. The firing rate of a single ANF is then $r_{\mathrm{Firing}}(t) = P_{\mathrm{Firing}}(t)/\Delta t$; for LSR fibers, this is the rate $r_c$ used in Eq.~\ref{eq:ALSR}. All parameter values are taken from \citet{verhulstcomputational2018} and are listed in Table~\ref{table:ihc_an_params}.
\\

\begin{figure}[h!]
  \centering
  \includegraphics[width=0.6\textwidth]{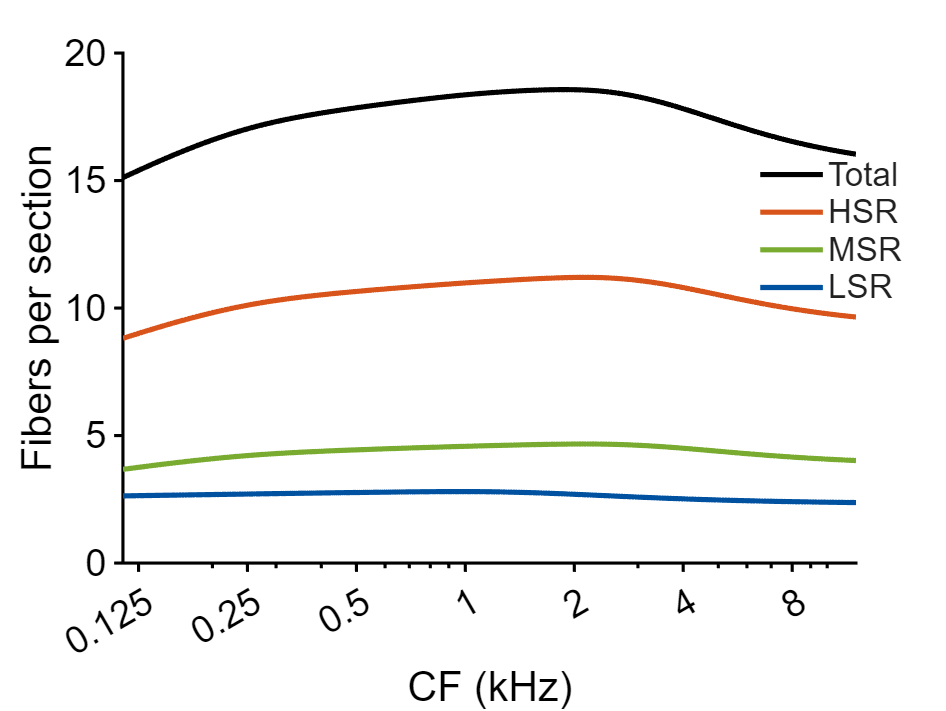}
  \caption{Number of ANFs per cochlear section as a function of CF, for the total population and for HSR, MSR and LSR fibers. The distribution is the NH ANF distribution of \citet{KeshishzadehPhD2021}, defined for the 401 AN channels between 113~Hz and 12~kHz.}
  \label{fig:ANF_dist}
\end{figure}

At each cochlear section, the AN is represented by three ANF types, which differ in their spontaneous firing rate. HSR fibers have a spontaneous firing rate of 68.5 spikes/s, MSR fibers have a rate of 10 spikes/s, and LSR fibers have a rate of 1 spike/s. The number of ANFs per cochlear section varies with CF and follows the normal-hearing (NH) ANF distribution of \citet[Section~3.5.1]{KeshishzadehPhD2021}, which was also used in \citet{Keshishzadeh2021} (profile N in their Figure~3). This distribution was obtained by mapping the averaged synapse counts of control rhesus monkeys \citep{Valero2017} to the human cochlea with the Greenwood place--frequency map \citep{Greenwood1990} and fitting a smoothing spline across the model CFs. The resulting total population was then multiplied by proportions of 60\% HSR, 25\% MSR and 15\% LSR fibers, based on cat data \citep{Liberman1978}. In total, the distribution ranges from about 15--16 fibers per section at the lowest and highest CFs to a maximum of 18.6 fibers near 1.9~kHz (Figure~\ref{fig:ANF_dist}). The number of LSR fibers per section ($n_{\mathrm{LSR},c}$ in Eq.~\ref{eq:ALSR}) varies between 2.4 and 2.8, with a maximum near 1~kHz. It is therefore nearly constant across CF.
\\

\subsubsection{Stateful IHC and AN implementation}\label{subsec:stateful}
In the original implementation \citep{verhulstcomputational2018}, the IHC and AN stages are evaluated after the cochlear simulation, using the complete time-domain BM velocity signal. For the MEMR feedback loop (Section~\ref{subsec:feedback}), the AN output must be available while the cochlear simulations are running to modify the ME filter parameters based on the MEMR. Both model stages were therefore rewritten such that all their internal state variables (membrane potential, channel activations, vesicle pools and refractory history) are carried over from one call to the next. The 50-ms adaptation period at the resting state is only applied during the first call. As a result, the IHC and AN responses can be computed block by block during the simulation, with a result numerically identical to evaluating both stages afterwards on the full BM signal. In contrast to the original model, which decimated the IHC potential by a factor of five, the AN stage is now evaluated at the full sampling frequency of 100~kHz, so no decimation filter is needed between the IHC and AN stages, and $A_{\mathrm{LSR}}$ (Section~\ref{subsec:feedback}) can be updated at every time step of the cochlear model. Without MEMR feedback, this change has a negligible effect on the AN output: for the same 90~dB sound pressure level (SPL) elicitor waveform, with $A_{\mathrm{LSR}}$ evaluated over consecutive 10~ms blocks in both cases, the maximum $A_{\mathrm{LSR}}$ was $1.106\cdot10^{5}$~spikes/s with the present implementation, compared to $1.11\cdot10^{5}$~spikes/s with the original implementation.

\subsection{ME reflectance and absorbance}
The MEMR can be measured as a change in reflectance, absorbance or ear-canal (EC) pressure in response to a probe stimulus. In the recordings adopted to calibrate and validate the model \citep{Devolder2026MEMR}, a click probe was presented through the probe loudspeaker, and the EC pressure $P_{\mathrm{ec}}$ in response to this click was recorded by the probe microphone under two conditions: with and without a preceding MEMR elicitor, referred to as $P_{\mathrm{ec,MEMR}}$ and $P_{\mathrm{ec,baseline}}$, respectively. Following \citet{bharadwajcrossspeciesnodate}, the MEMR is quantified as the change in the EC pressure spectrum:
\begin{equation}
    \Delta P_{\mathrm{ec}}(f)\;[\mathrm{dB}] = 20\,\log_{10}\frac{|P_{\mathrm{ec,MEMR}}(f)|}{|P_{\mathrm{ec,baseline}}(f)|}.
    \label{eq:dPec}
\end{equation}
Because the MEMR changes the ME impedance ($Z_{ME}$), it changes the part of the click that is reflected at the TM, and thereby $P_{\mathrm{ec}}$. The reflectance ($\Gamma$) is defined as the ratio of the reflected ($P^{-}$) to the incident ($P^{+}$) pressure wave:
\begin{equation}
    \Gamma(f) = \frac{P^{-}(f)}{P^{+}(f)}.
\end{equation}
The microphone does not record $P^{-}$ separately, but the total pressure at the probe, which is the sum of the incident and reflected waves. For a uniform, lossless EC with a probe at distance $L$ from the TM, $P_{\mathrm{ec}} = P^{+}\left(1 + \Gamma\, e^{-2jkL}\right)$, with $k = 2\pi f/c$. If $P^{+}$ is the same with and without the elicitor, Eq.~\ref{eq:dPec} therefore becomes
\begin{equation}
    \Delta P_{\mathrm{ec}}(f)\;[\mathrm{dB}] = 20\,\log_{10}\frac{\left|1+\Gamma_{\mathrm{MEMR}}(f)\,e^{-2jkL}\right|}{\left|1+\Gamma_{\mathrm{baseline}}(f)\,e^{-2jkL}\right|}.
    \label{eq:dPec_gamma}
\end{equation}
$\Delta P_{\mathrm{ec}}$ thus depends not only on the change in reflectance, but also on the probe-to-TM distance and on the probe itself. Eq.~\ref{eq:dPec_gamma} assumes a probe source impedance matched to the characteristic impedance of the EC, so that $P^{+}$ is not altered by waves reflected back from the probe. We model the measured $\Delta P_{\mathrm{ec}}$ under this matched-source assumption, with $\Gamma$ computed with the ME model (Eq.~\ref{eq:ec_tm}) and $L = 15$~mm, a typical value for an adult EC with an inserted probe tip. The consequences of these assumptions are discussed in Section~\ref{subsec:disc_approx}. We refer to $\Delta P_{\mathrm{ec}}$ as the `MEMR response', both for the measured and the simulated quantity.
\\

\subsection{MEMR reference data}\label{subsec:refdata}

To calibrate and construct the MEMR model, we adopted measured MEMR data ($\Delta P_{\mathrm{ec}}$) from 19 young normal-hearing (yNH) individuals. The measurement and population specifics can be found in \cite{Devolder2026MEMR}. These data contain critical information about the change in $Z_{ME}$ and how this change is related to the elicitor level. Importantly, the MEMR elicitors were 120~ms broadband noise bursts between 0.5 and 8.5~kHz, with a spectral roll-off chosen to yield an approximately flat cochlear excitation pattern, following the protocol of \cite{bharadwajcrossspeciesnodate}. The stimuli were presented at input levels between 40 and 90 dB SPL. In the simulations, the same elicitor waveform was used (167~ms, with the 120~ms noise burst starting at 42~ms), resampled to the model sampling frequency and scaled such that the root mean square (RMS) of the noise burst corresponds to the nominal elicitor level. In the following sections, we explain how the change in $Z_{ME}$ is inferred from the measured MEMR. 
\\

 Further, to test hypotheses regarding the effect of SNHL on the MEMR, older normal-hearing (oNH) and older hearing-impaired (oHI) groups were measured as well \citep{Devolder2026MEMR}. The yNH group comprised 19 participants aged 21--35 years, whereas the oNH and oHI groups included 11 and 13 participants aged 46--62 and 47--65 years, respectively. All groups were approximately balanced by sex. NH was defined as pure-tone thresholds of $\leq 20$~dB HL at all conventional audiometric frequencies between 125~Hz and 8~kHz. Only ears with type A or As tympanograms were included to minimize the likelihood of conductive hearing loss, and one ear per participant, corresponding to the ear with the better audiometric thresholds, was selected for testing. In the simulations, the older groups were assumed to have a reduced number of LSR ANFs, representing a model assumption of age-related neural degeneration.



\subsection{ME model}\label{subsec:ME_model_section}
A suitable ME model for estimating the change in $Z_{ME}$ and quantifying the effect of stapedius muscle contraction on ME transduction needs to meet several criteria. 1) It must simulate the reflectance change as a function of the stapedius contraction. 2) It should be possible to integrate it into the time-domain model. 3) It should be adaptable based on cochlear or AN responses, and therefore sensitive to changes associated with SNHL.
\\

The O'Connor and Puria (2008) ME model meets these criteria and consists of one mechanical and two acoustic parts, coupled through transformers \citep{OConnorPuria2008MiddleEarModelParams}. Figure~\ref{fig:TL_model}b schematically illustrates the transformed version of the combined acoustic and mechanical ME model of which the variables were redefined to obtain a purely acoustic model. Table~\ref{table:puria_param} contains the original parameters of the acoustic and mechanical model, as well as the transformed values used in the purely acoustic model. For the sake of simplicity, from now on we will only work with and refer to the transformed values. The middle and inner ear are modeled as a lumped-parameter model, while the TM is modeled as an acoustic TL with characteristic impedance $Z_{0tm}$ and a wave propagation delay $T_{tm}$.
\\

This formulation focuses on the tympanic-membrane--ossicular-chain--cochlear (TMOC) subsystem and does not explicitly model the EC or middle-ear cavity (MEC). Instead, the EC pressure $P_{\mathrm{ec}}$ is assumed to approximate the pressure at the lateral surface of the TM, $P_{\mathrm{tm}}$, while the measured MEC pressure $P_{\mathrm{mec}}$ is assumed to approximate the pressure at its medial surface, $P_{\mathrm{cav}}$. The pressure difference across the TM is therefore approximated as
\[
P_{\Delta\mathrm{tm}}
=
P_{\mathrm{tm}}-P_{\mathrm{cav}}
\approx
P_{\mathrm{ec}}-P_{\mathrm{mec}},
\]
and is used as the sole input to the TMOC model. This formulation approximately isolates the TMOC subsystem from the surrounding EC and MEC acoustics and simplifies parameter estimation. However, it consequently neglects the direct action of MEC pressure on the oval and round windows. These pressure approximations are most physically applicable at low frequencies, although they are retained over the full modeled frequency range to reduce model complexity \citep{OConnorPuria2008MiddleEarModelParams}. Consistent with this formulation, the ME input impedance $Z_{\mathrm{ME}}$ is approximated here by the TMOC input impedance $Z_{\mathrm{tmoc}}$.
\\



\begin{table}[t]
\centering

\begin{tabular}{@{}llllcll@{}}
\toprule
\textbf{Symbol} & \textbf{Description} & \textbf{Original} & \textbf{Transform} & \textbf{Transformed} & \textbf{Units} \\
\midrule
$R_{\mathrm{sc}}$  & Annular ligament resistance & \num{2.99e10}   & $\times\left(\dfrac{A_{\mathrm{fp}}}{A_{\mathrm{tm}}\,\mathrm{NLR}}\right)^2$ & \num{4.846e7}  & \si{\kilogram\per\second\per\metre^{4}} \\
$K_{\mathrm{sc}}$  & Annular ligament stiffness  & \num{1.11e14}   & $\times\left(\dfrac{A_{\mathrm{fp}}}{A_{\mathrm{tm}}\,\mathrm{NLR}}\right)^2$ & \num{1.799e11} & \si{\kilogram\per\second\squared\per\metre^{4}} \\
$M_{\mathrm{s}}$   & Stapes mass                 & \num{3.55e5}    & $\times\left(\dfrac{A_{\mathrm{fp}}}{A_{\mathrm{tm}}\,\mathrm{NLR}}\right)^2$ & \num{5.753e2}  & \si{\kilogram\per\metre^{4}} \\[4pt]

$R_{\mathrm{isj}}$ & Inco--stapedial joint resistance & \num{3.04e-2}   & $\div (A_{\mathrm{tm}}\mathrm{NLR})^{2}$ & \num{4.997e6}  & \si{\kilogram\per\second\per\metre^{4}} \\
$K_{\mathrm{isj}}$ & Inco--stapedial joint stiffness  & \num{1.0e4}     & $\div (A_{\mathrm{tm}}\mathrm{NLR})^{2}$ & \num{1.644e12} & \si{\kilogram\per\second^{2}\per\metre^{4}} \\[4pt]

$M_{\mathrm{i}}$   & Incus mass                        & \num{7.3e-6}    & $\div (A_{\mathrm{tm}}\mathrm{NLR})^{2}$ & \num{1.200e3}  & \si{\kilogram\per\metre^{4}} \\[4pt]

$R_{\mathrm{imj}}$ & Inco--malleus joint resistance & \num{4.56e-2}   & $\div (A_{\mathrm{tm}}\mathrm{NLR})^{2}$ & \num{7.495e6}  & \si{\kilogram\per\second\per\metre^{4}} \\
$K_{\mathrm{imj}}$ & Inco--malleus joint stiffness  & \num{1.46e3}    & $\div (A_{\mathrm{tm}}\mathrm{NLR})^{2}$ & \num{2.400e11} & \si{\kilogram\per\second^{2}\per\metre^{4}} \\[4pt]

$M_{\mathrm{m}}$   & Malleus mass      & \num{3.24e-6}   & $\div A_{\mathrm{tm}}^{2}$ & \num{9.000e2}  & \si{\kilogram\per\metre^{4}} \\
$K_{\mathrm{m}}$   & Malleus stiffness & \num{504}       & $\div A_{\mathrm{tm}}^{2}$ & \num{1.400e11} & \si{\kilogram\per\second^{2}\per\metre^{4}} \\
$R_{\mathrm{m}}$   & Malleus resistance& \num{0.14}      & $\div A_{\mathrm{tm}}^{2}$ & \num{3.889e7}  & \si{\kilogram\per\second\per\metre^{4}} \\[4pt]

$A_{\mathrm{fp}}$  & Stapes footplate area & \num{3.14e-6}   & $\times 1$ & \num{3.14e-6}   & \si{\metre^{2}} \\
$\mathrm{NLR}$     & Incus-malleus lever ratio         & \num{1.3}       & $\times 1$ & \num{1.3}       & --- \\
$A_{\mathrm{tm}}$  & TM area          & \num{6e-5}      & $\times 1$ & \num{6e-5}      & \si{\metre^{2}} \\
$Z_{0\mathrm{tm}}$ & TM characteristic impedance & \num{10.5e7}    & $\times 1$ & \num{10.5e7}    & \si{\kilogram\per\second\per\metre^{4}} \\
$T_{\mathrm{tm}}$  & TM transmission delay & \num{4.61e-5}   & $\times 1$ & \num{4.61e-5}   & \si{\second} \\
\bottomrule
\end{tabular}


\caption{Baseline parameters of the combined mechanical/acoustic model and their transformed equivalents for the purely acoustic O'Connor--Puria (2008) ME model. Transformations follow the impedance-block rules used in the implementation: $Z_{\mathrm{scT}}=Z_{\mathrm{sc}}\!\left(\frac{A_{\mathrm{fp}}}{A_{\mathrm{tm}}\,\mathrm{NLR}}\right)^2$, $Z_{\mathrm{isjT}}=\frac{Z_{\mathrm{isj}}}{(A_{\mathrm{tm}}\mathrm{NLR})^2}$, $Z_{\mathrm{iT}}=\frac{Z_{\mathrm{i}}}{(A_{\mathrm{tm}}\mathrm{NLR})^2}$, $Z_{\mathrm{imjT}}=\frac{Z_{\mathrm{imj}}}{(A_{\mathrm{tm}}\mathrm{NLR})^2}$, $Z_{\mathrm{mT}}=\frac{Z_{\mathrm{m}}}{A_{\mathrm{tm}}^2}$. Component parameters in each block inherit the same factor.}
\label{table:puria_param}

\end{table}

Based on the current understanding of the MEMR, its effect can be simulated by increasing the stiffness of the annular ligament (AL), $K_{al}$. In the original model, the stapes--cochlear branch contains the AL resistance and stiffness ($R_{al}$ and $K_{al}$), the cochlear input resistance ($R_{c}$) and the round-window stiffness ($K_{rw}$). Because these elements are in series with each other, it is difficult to infer them individually from measurements. However, this difficulty can be avoided by combining the stiffnesses and resistances. Therefore, $K_{\mathrm{sc}}=K_{\mathrm{al}}+K_{\mathrm{rw}}$ is chosen to be the variable parameter as a function of MEMR activation.  The same applies to $R_{\mathrm{sc}}=R_{\mathrm{al}}+R_{\mathrm{c}}$. The initial parameters of the ME model are presented in Table~\ref{table:puria_param}.

Since we want to infer the MEMR-induced change in $Z_{ME}$ from the measured change in EC pressure, we need to find the reflectance at the TM-EC junction ($\Gamma_{ec/tm}(\omega)$). To simulate these reflections at the TM, and find $Z_{tmoc}$, it is also required to calculate the reflectance at the TM-OC junction ($\Gamma_{oc/tm}$). This reflection can be found by using the TM characteristic impedance ($Z_{0,tm}$) and load impedance, where the TM load impedance corresponds to the ossicular chain impedance $Z_{oc}$. We get an expression for $\Gamma_{oc/tm}$:
\begin{equation}
    \Gamma_{oc/tm}(\omega) \;=\; \frac{P^-(\omega)}{P^+(\omega)}
    \;=\;
    \frac{\dfrac{Z_{oc}(\omega)}{Z_{0,\mathrm{tm}}} - 1}
     {\dfrac{Z_{oc}(\omega)}{Z_{0,\mathrm{tm}}} + 1}
     \label{eq:octm_reflectance}
\end{equation}

such that the TM input impedance $Z_{tmoc}(\omega)$ becomes: 
\begin{equation}
    Z_{tmoc}(\omega)
    = \frac{P_{tm}(\omega)}{U_{tm}(\omega)}
    = Z_{0,tm}\,
    \frac{1 + \Gamma_{oc/tm}\,e^{-i\,2\omega T_{tm}}}{1 - \Gamma_{oc/tm}\,e^{-i\,2\omega T_{tm}}}.
    \label{eq:Ztmoc}
\end{equation}

Finally, this yields the expression for the reflectance at the TM as a unitless parameter, from which the EC pressure at the probe follows (Eq.~\ref{eq:dPec_gamma}):

\begin{equation}
    \Gamma_{ec/tm}(\omega) \;=\; \frac{P^-(\omega)}{P^+(\omega)}
    \;=\;
    \frac{\dfrac{Z_{tmoc}}{Z_{0,ec}} (\omega) - 1}
     {\dfrac{Z_{tmoc}}{Z_{0,ec}} (\omega) + 1}
     \label{eq:ec_tm}
\end{equation}
with $Z_{0,ec}$ as the characteristic impedance of the EC, calculated as $Z_{0,ec} = \frac{\rho c}{A_{ec}}$, where $\rho = 1.225 \space kg/m^3$ is the density of air, $c = 343 \space m/s$ the velocity of sound in air, and $A_{ec} = 44.18 \cdot 10^{-6} m^2$ is the average cross-sectional area of the EC \citep{Merchant2023CHL}.
\\

Hereafter, $\Gamma_{ec/tm}(\omega)$ is written as $\Gamma$. Because the aim is to capture how the MEMR alters ME transmission, rather than to fit every acoustic parameter exactly, the model does not need to reproduce the absolute EC pressure. Instead, it must reproduce the MEMR-induced change in EC pressure at the probe, which is obtained from $\Gamma$ with and without MEMR activation using Eq.~\ref{eq:dPec_gamma} with $L = 15$~mm. This simulated $\Delta P_{\mathrm{ec}}$ is compared with the measured $\Delta P_{\mathrm{ec}}$ (Eq.~\ref{eq:dPec}). Because the probe microphone records the sum of the incident and reflected waves, $\Delta P_{\mathrm{ec}}$ also depends on the probe and on the EC between probe and TM. We therefore also report the change in reflectance magnitude,
\begin{equation}
    \Delta|\Gamma|\;[\mathrm{dB}] = 20\,\log_{10}\frac{|\Gamma_{MEMR}|}{|\Gamma_{baseline}|},
    \label{eq:dGamma}
\end{equation}
which isolates the MEMR effect at the TM and is the quantity that would be measured if the reflected wave could be recorded separately from the incident wave (Section~\ref{subsec:disc_approx}).

\subsection{Modeling MEMR reflections}\label{subsec:memr-reflections}
\begin{figure}[h!]
  \centering
  \includegraphics[width=\linewidth]{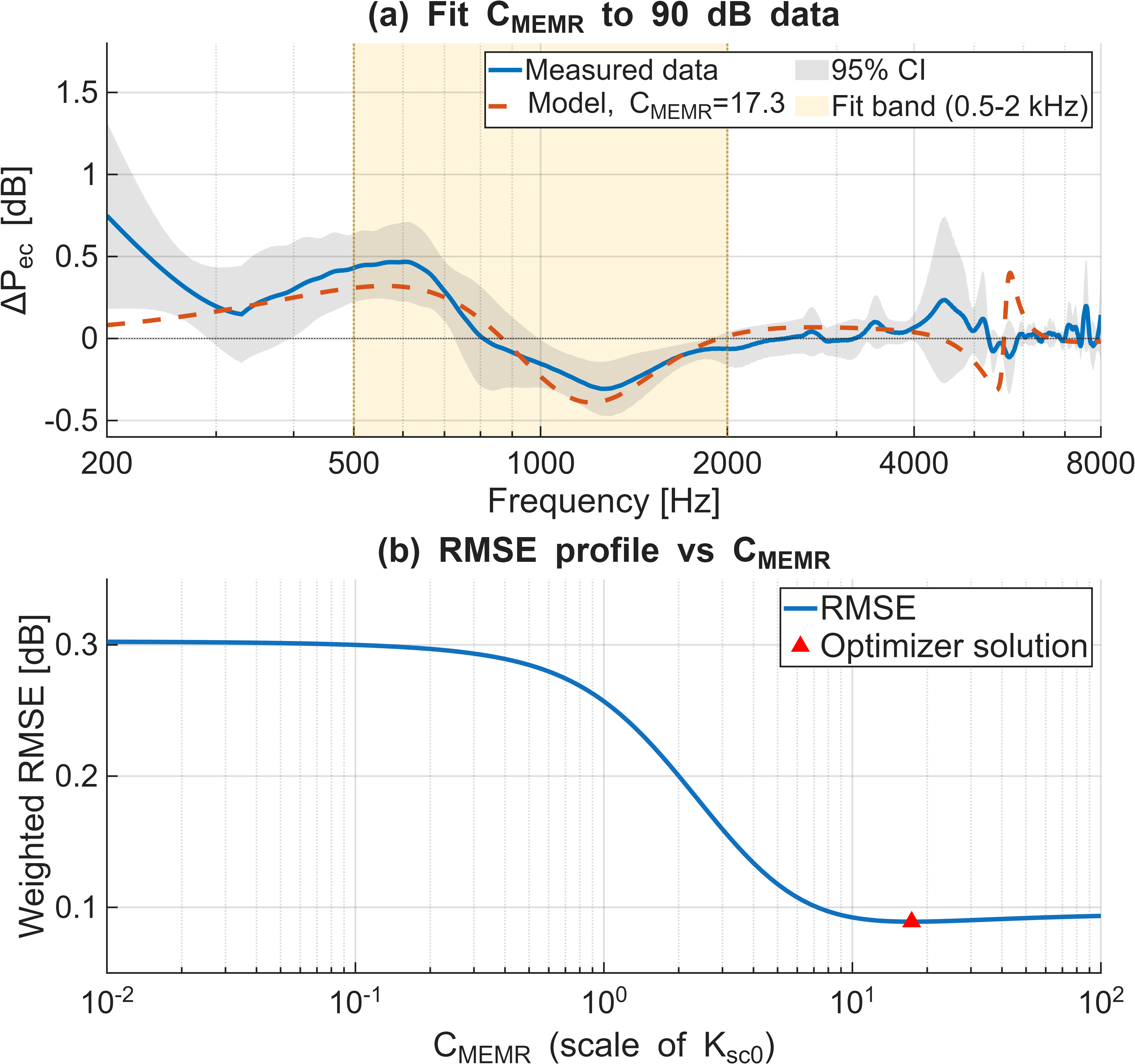}
  \caption{
  a) Simulated and measured MEMR-induced change in EC pressure ($\Delta P_{\mathrm{ec}}$) for the 90~dB~SPL elicitor across the full measured frequency range (0.2--8~kHz), with the measured 95\% confidence interval, for the optimized $C_{MEMR}$ value. The shaded band marks the frequency range used for the fit (0.5--2~kHz); outside this band, the data were not used for the fit and are less reliable \citep{Devolder2026MEMR}.
  Simulations were performed with the O'Connor and Puria (2008) ME model by multiplying $K_{sc}$ with $C_{MEMR}$~\citep{OConnorPuria2008MiddleEarModelParams}, assuming a probe source matched to the EC and a probe-to-TM distance of 15~mm (Eq.~\ref{eq:dPec_gamma}); the sharp feature near 5.7~kHz is the pressure minimum at the probe ($f = c/4L$).
  b) $C_{MEMR}$ optimization curve showing the weighted RMSE in~dB as a function of $C_{MEMR}$.  
  Data represent averaged MEMR responses across 19 yNH individuals, measured following the protocol of \citet{bharadwajcrossspeciesnodate} \citep{Devolder2026MEMR}.}
  \label{fig:optKsc}
\end{figure}

The MEMR is known to contract the stapedius muscle \citep{Liden1964StapediusSpeech} and we assume that it enhances the stiffness of the stapes--cochlear impedance $Z_{sc}$. To quantify this, $K_{sc}$ is varied by multiplication of the initial value of the stapes--cochlear stiffness $K_{sc0}$ with a varying scalar which we will call the MEMR factor or $C_{MEMR}$. This gives: $K_{sc} = C_{MEMR} \cdot K_{sc0}$ with $K_{sc0}$ the initial value of $K_{sc}$ given in Table~\ref{table:puria_param}, where $C_{MEMR}$ is estimated by minimizing the difference between the simulated and measured MEMR-induced change in EC pressure. The measured curve, used for this approximation, is the average $\Delta P_{\mathrm{ec}}$ of the yNH group for the described MEMR elicitor with an input level of 90 dB SPL; the simulated curve is $\Delta P_{\mathrm{ec}}$ for a matched source and $L = 15$~mm (Eq.~\ref{eq:dPec_gamma}). Note that this curve is an average across ears with different, unknown EC geometries; the fit $C_{\mathrm{MEMR}}$ should therefore be interpreted as an estimate for a representative ear under these assumptions (Section~\ref{subsec:disc_approx}). Because the measurements were only analyzed in the 0.5--2~kHz range, where they were deemed most reliable, we only fit our model within this frequency band \citep{Devolder2026MEMR}. A nonlinear least-squares solver (lsqnonlin, Matlab 2025a) was used to estimate $C_{MEMR}$. An optimal value of $C_{MEMR} = 17.3$ was found, with a weighted root mean square error (RMSE) of 0.089~dB over 197 data points across frequency. The RMSE profile is, however, flat above $C_{MEMR} \approx 10$ (0.093~dB at $C_{MEMR} = 100$), so that values below about 5 are clearly excluded by the data, whereas the upper limit is only weakly constrained. For comparison, interpreting the same data as a change in reflectance magnitude ($\Delta|\Gamma|$, Eq.~\ref{eq:dGamma}) yields $C_{MEMR} = 2.33$ with an RMSE of 0.100~dB (Section~\ref{subsec:disc_approx}). Further details of the optimization and the frequency weighting can be found in Appendices~\ref{app:calculations} and~\ref{app:weighting}, respectively. The final fit of the model to the empirical MEMR data and its optimization curve are shown in Figure~\ref{fig:optKsc}a and b, respectively; panel a) shows the full measured frequency range, with the fit band shaded. Notice that $C_{MEMR}$ is fit based purely on the magnitude of the pressure change, without regard to the phase response. Also, as a first approximation, we only estimated the value for a 90 dB SPL elicitor here.

\subsection{Integration of ME model}
The ME model, with its baseline and MEMR-activated $K_{sc}$, replaces the ME filter of the cochlear TL model. In the original model, forward ME transmission is a first-order bandpass filter (600--4000~Hz) with a forward pressure gain of 18~dB \citep{verhulstcomputational2018}, based on the scala vestibuli and stapes velocity measurements of \cite{puria2003}.

Ideally, the cochlear model would be driven by the pressure across the cochlear impedance $Z_c$. However, the stapes and cochlear parameters cannot be separated in the ME model (Section~\ref{subsec:ME_model_section}). Because the two blocks are in series, their common volume velocity $U_{sc} = A_{fp}V_{st}$ depends only on their sum $Z_{sc} = Z_s + Z_c$, which includes the round-window stiffness $K_{rw}$ through $K_{sc}$. Assuming a purely resistive cochlear load, as in both the ME and the cochlear model, the cochlear input pressure is approximated as
\begin{equation}
    P_c = R_{sc}\,A_{fp}\,V_{st} = R_{sc}\,U_{sc}.
\end{equation}
Since $R_{sc} = R_{al} + R_c$ includes the AL resistance, $P_c$ is strictly the pressure across the whole stapes--cochlear branch. The MEMR acts only on $K_{sc}$, so $R_{sc}$ is constant and $P_c$ is a scaled version of $U_{sc}$.

\begin{figure}[h!]
  \centering
  \includegraphics[scale=0.5]{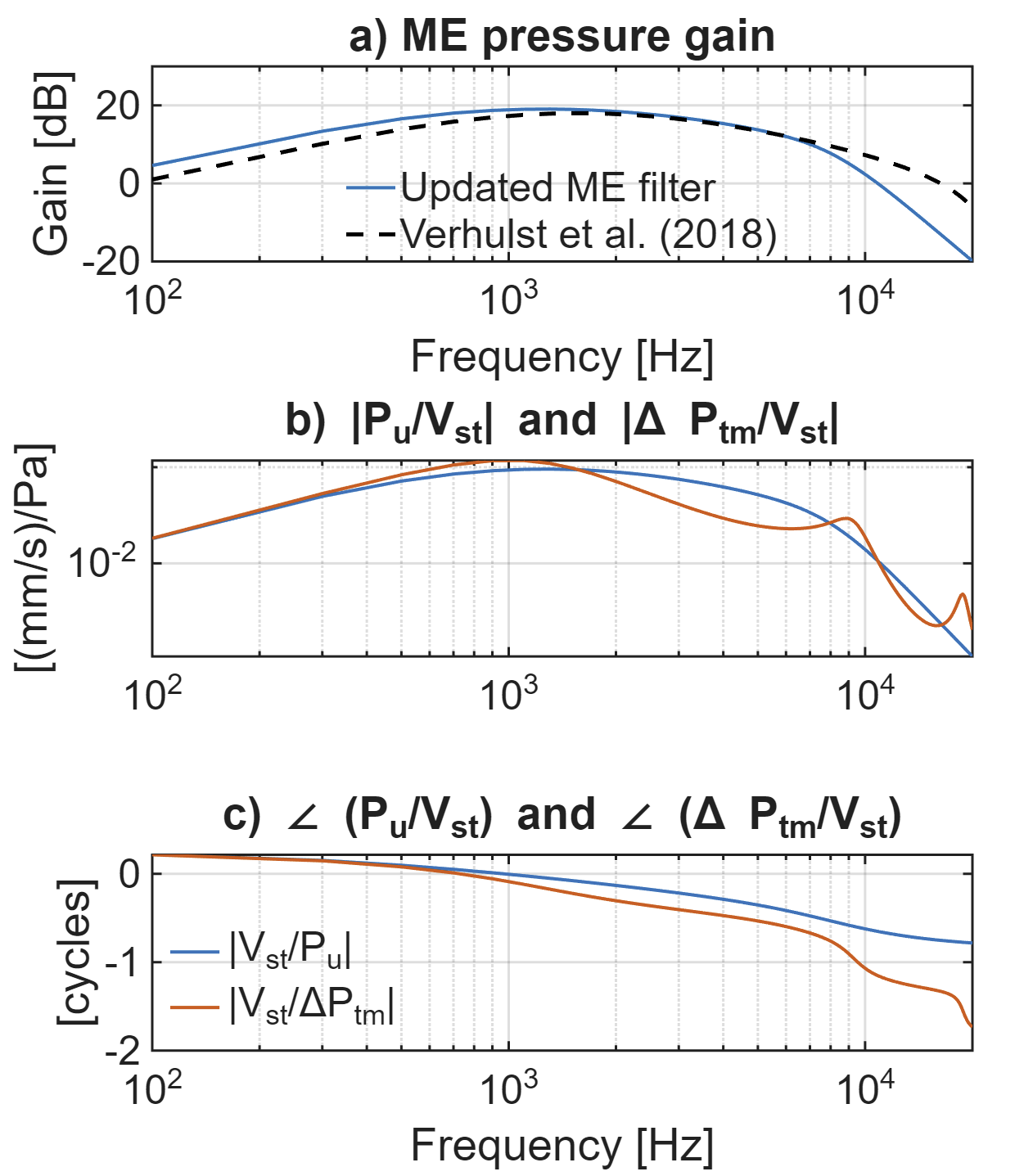}
  \caption{a) Forward ME pressure gain between umbo pressure and cochlear pressure based on the ME model~\citep{OConnorPuria2008MiddleEarModelParams} and the ME filter, modeled as a first-order Butterworth filter with critical band 600--4000~Hz~\citep{verhulstcomputational2018}. \boldsymbol{$P_u/V_{st}$}: Transfer function relating umbo pressure ($P_u$) to stapes velocity ($V_{st}$).  \boldsymbol{$\Delta P_{tm}/V_{st}$}: Transfer function relating trans-TM pressure ($\Delta P_{tm}$) to stapes velocity. b) Magnitude of  $P_u/V_{st}$ and $\Delta P_{tm}/V_{st}$ in (mm/s)/Pa as a function of frequency. c) Phase shift of $P_u/V_{st}$ and $\Delta P_{tm}/V_{st}$ in cycles as a function of frequency. Simulations were performed with the ME model by O'Connor and Puria (2008).}
  \label{fig:skip_TM}
\end{figure}

$P_c$ replaces only the forward Butterworth filter applied to the stimulus $P_{stim}$ (Figure~\ref{fig:TL_model}a). The reverse ME filter, which acts on waves traveling from the cochlea back to the umbo and has the same frequency response without the gain, is left unchanged. The ME boundary parameters $R_{ME}$ and $M_{ME}$ of the cochlear model are also kept constant, even though the ME-model parameters change. They are kept constant because they are needed for the boundary condition, because changing $R_{ME}$ can cause standing waves between the ME boundary and the traveling-wave peak \citep{Shera1991}, and because they cannot be derived from the ME model, in which only the pressure across and the volume velocity through the whole branch are available. This is consistent with the aim of this work: to model how the MEMR changes ME transmission across frequency, not to describe the ME--cochlear coupling exactly. Figure~\ref{fig:skip_TM}a compares the resulting umbo-to-cochlea pressure gain with the original Butterworth filter.


The ME model represents the TM as a lossless TL with characteristic impedance $Z_{0,tm}$ (Eqs.~\ref{eq:octm_reflectance} and~\ref{eq:Ztmoc}). This frequency-domain (phasor) description suffices for the reflectance calculations, but cannot be inserted directly into the time-domain cochlear model. A time-domain equivalent would add considerable complexity, introduce standing waves and move the model away from the original cochlear framework, so it was considered beyond the scope of this work. The TM is therefore omitted from the path to the cochlea: the cochlear model is driven through the transfer function from umbo pressure $P_u$ to $V_{st}$, rather than from trans-TM pressure $\Delta P_{tm}$ to $V_{st}$.

Figure~\ref{fig:skip_TM}b and c show the effect of this simplification. The two transfer functions agree well below 1~kHz, diverge gradually above 1~kHz and differ most above 10~kHz, but their overall shape is preserved. Changes in TM properties caused by stapedius contraction are not captured.

\subsection{Feedback loop}\label{subsec:feedback}
The MEMR is modeled as a feedback loop from the AN to the ME: $C_{\mathrm{MEMR}}$, and thus $K_{sc}$, is driven by the LSR activation $A_{\mathrm{LSR}}$, because the MEMR is hypothesized to be triggered by the summed activity of LSR ANFs across CFs \citep{Kobler1992Stapedius}. Since the IHC and AN stages carry their state over between calls (Section~\ref{subsec:stateful}), $A_{\mathrm{LSR}}$ is computed at every time step $n$ as a sliding RMS over the last 10~ms:

\begin{equation}
    A_{\mathrm{LSR}}[n] \;=\; \sum_{c=1}^{N_{\mathrm{CF}}}
    \sqrt{\frac{n_{\mathrm{LSR},c}}{W_n}\sum_{m=n-W_n+1}^{n} r_c^{2}[m]},
    \qquad W_n = \min(W,\,n+1),\quad W = 10^3 ,
    \label{eq:ALSR}
\end{equation}
where $r_c[m]$ is the single-fiber LSR firing rate (spikes/s) of channel $c$ at $f_s = 100$~kHz, $n_{\mathrm{LSR},c}$ is the CF-dependent number of LSR fibers in that channel \citep{Keshishzadeh2021}, and $N_{\mathrm{CF}}$ is the number of channels. During the first 10~ms ($n < W$), the average is taken over the $n+1$ available samples. For efficiency, the IHC and AN stages are evaluated in blocks of at most $10^3$ samples; since $C_{\mathrm{MEMR}}$ depends on $A_{\mathrm{LSR}}$ delayed by $10^3$ samples (Eq.~\ref{eq:memr_system}), this gives exactly the same result as a sample-by-sample evaluation.

\begin{figure}[h!]
  \centering
  \includegraphics[scale=0.4]{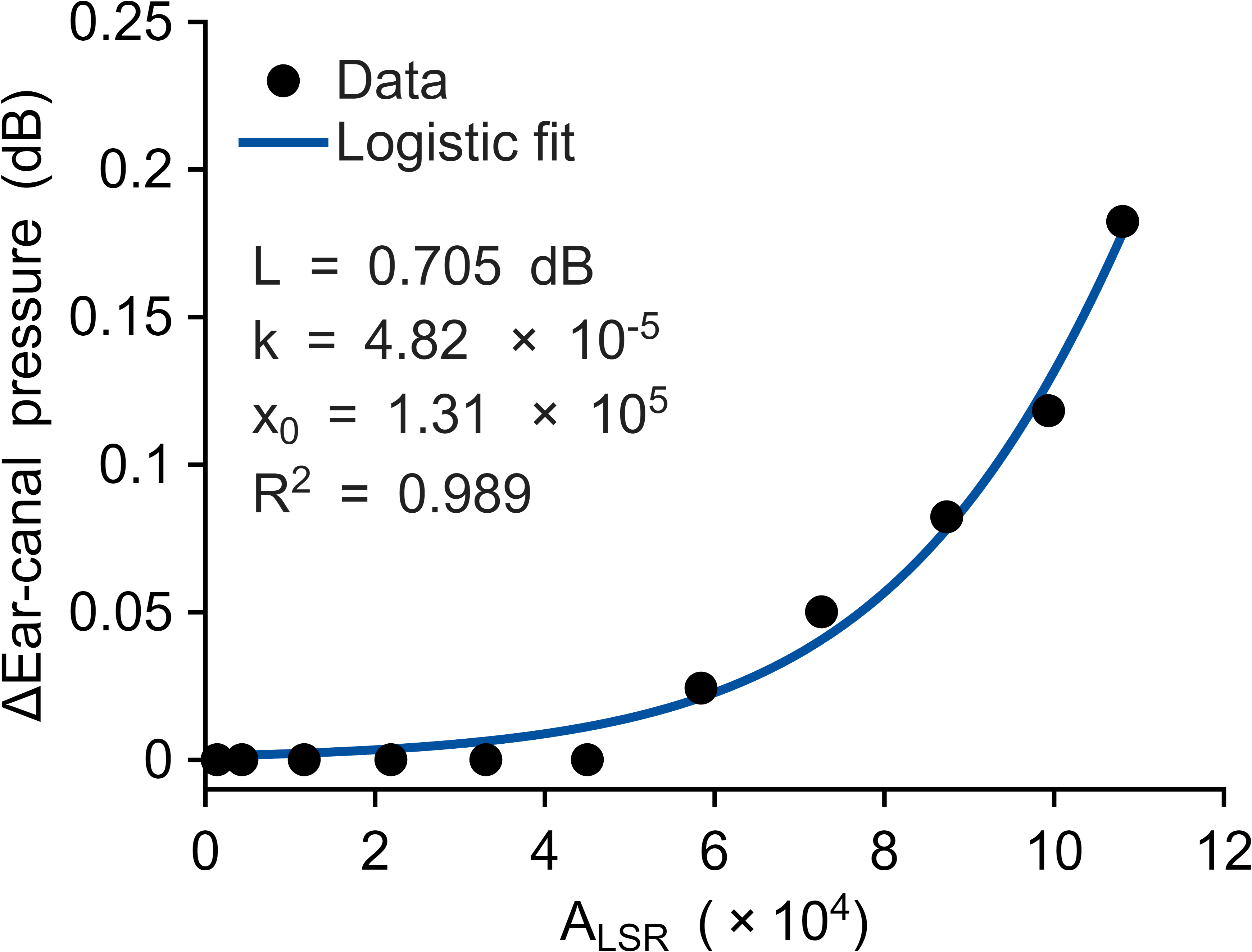}
  \caption{Logistic fit (Eq.~\ref{eq:logistic}) of the measured $\Delta$ EC pressure (dB; median of 19 yNH participants) as a function of the LSR activation $A_{\mathrm{LSR}}$. For each elicitor level, $A_{\mathrm{LSR}}$ was simulated with the integrated model for the same elicitor without MEMR feedback.}
  \label{fig:logistic_fit}
\end{figure}

The measured growth function, i.e., the baseline-corrected change in EC pressure (mean $|\Delta \mathrm{dB}|$ over 0.5--2~kHz, median over the 19 yNH participants) at each elicitor level, was expressed as a function of the $A_{\mathrm{LSR}}$ simulated for the same elicitor without MEMR feedback, and fitted with a three-parameter logistic function:
\begin{equation}
    \Delta P_{\mathrm{ec}}(A_{\mathrm{LSR}}) = \frac{G_{\max}}{1 + e^{-\beta\,(A_{\mathrm{LSR}} - A_0)}},
    \label{eq:logistic}
\end{equation}
with ceiling $G_{\max}$ (dB), slope $\beta$ and midpoint $A_0$. A logistic function was preferred over exponential forms because it saturates, as expected physiologically, and sigmoid functions have been used before to describe MEMR growth \citep{bharadwajcrossspeciesnodate}. The parameters were estimated by least squares (Nelder--Mead simplex, Matlab) on the normalized axis $A_{\mathrm{LSR}}/\max(A_{\mathrm{LSR}})$, with $G_{\max} > 0$ and $\beta > 0$ enforced by fitting their logarithms and a grid of starting points to avoid local minima. On the original axis, this gives $G_{\max} = 0.705$~dB, $\beta = 4.82\cdot10^{-5}$~(spikes/s)$^{-1}$ and $A_0 = 1.305\cdot10^{5}$~spikes/s ($R^2 = 0.989$, RMSE $= 0.006$~dB; Figure~\ref{fig:logistic_fit}). Because the measurements stop before saturation, $G_{\max}$ is only weakly constrained (95\% confidence interval $\pm 1.93$~dB), and $A_0$ lies above the largest $A_{\mathrm{LSR}}$ in the fit.

The logistic function gives the MEMR in dB of EC pressure, whereas the ME model needs a stiffness factor. Their relation, $\mathcal{M}(C_{\mathrm{MEMR}})$, follows from the ME model itself: the growth metric (mean $|\Delta P_{\mathrm{ec}}|$ over 0.5--2~kHz, matched source, probe 15~mm from the TM) increases monotonically with $C_{\mathrm{MEMR}}$ but saturates strongly, e.g., 0.020, 0.075, 0.142, 0.204 and 0.229~dB for $C_{\mathrm{MEMR}} = 1.29$, 2.33, 5, 17.3 and 100. A stiffness increase proportional to the growth in dB would therefore strongly overestimate $C_{\mathrm{MEMR}}$ at moderate levels. Instead, the target $C_{\mathrm{MEMR}}$ is obtained by inverting $\mathcal{M}$:
\begin{equation}
    F(A_{\mathrm{LSR}}) = \mathcal{M}^{-1}\!\Big(\kappa\,\big[\,g(A_{\mathrm{LSR}}) - g(0)\,\big]\Big),
    \qquad
    g(A_{\mathrm{LSR}}) = \frac{G_{\max}}{1 + e^{-\beta\,(A_{\mathrm{LSR}} - A_0)}} ,
    \label{eq:form}
\end{equation}
so that there is no reflex at rest ($F(0) = 1$) and the simulated growth metric follows the measured growth function at every level. $\mathcal{M}^{-1}$ is evaluated by linear interpolation in a table of $\mathcal{M}(C_{\mathrm{MEMR}})$ for $1 \le C_{\mathrm{MEMR}} \le 100$, the upper bound also used in the fit of Section~\ref{subsec:memr-reflections}. The factor $\kappa = 1.154$ sets $F(A_{90}) = 17.3$, the 90~dB~SPL calibration of Section~\ref{subsec:memr-reflections}, where $A_{90} = 1.081\cdot10^{5}$ is the $A_{\mathrm{LSR}}$ for the 90~dB~SPL elicitor without feedback. It corrects for the growth function being a median over participants (0.177~dB at $A_{90}$), whereas $C_{\mathrm{MEMR}} = 17.3$ was fit to the mean spectrum (0.204~dB), and it leaves the shape of the growth function unchanged. Without feedback, Eq.~\ref{eq:form} gives $C_{\mathrm{MEMR}} = 1.33$, 2.69 and 17.3 for the 70, 80 and 90~dB~SPL elicitors. Since the data do not reach saturation, $G_{\max}$ and the steep rise of $C_{\mathrm{MEMR}}$ toward its upper limit above 90~dB~SPL are extrapolated rather than fitted.

The reflex also needs realistic dynamics, and the ME filter must adapt gradually to remain stable and to avoid introducing artifacts into the cochlea. Stapedius action potentials appear about 10~ms after the onset of a loud tone (10.5~ms on average for a 1~kHz tone at about 100~dB, contralateral elicitation; \citealp{PerlmanCase1939}; see also \citealp{Liden1964StapediusSpeech}). The resulting change in acoustic input impedance follows later, with a latency that decreases from about 100~ms just above the reflex threshold to about 50~ms at 30~dB above threshold \citep{Moller1961}. Maximum contraction is reached only after 100~ms or more \citep{Liden1964StapediusSpeech}: for a 500~Hz tone at 10~dB above threshold, 90\% of the maximum MEMR amplitude is reached after 232~ms on average \citep{Ramamoorthy2025ARLT}. In the model, a 10~ms delay represents the neural and muscular onset latency, and the later impedance change results from a gradual build-up of the reflex strength $y$ (in dB of the growth metric). $y$ follows its target $T(A_{\mathrm{LSR}}) = \kappa\,[g(A_{\mathrm{LSR}}) - g(0)]$, evaluated with $A_{\mathrm{LSR}}$ delayed by $D = 10^3$ samples (10~ms), with a time constant of $10^4$ samples (100~ms), and $C_{\mathrm{MEMR}}$ follows from $y$ through the ME model:
\begin{equation}
    y[n] = y[n-1] + \frac{T\big(A_{\mathrm{LSR}}[n-D]\big) - y[n-1]}{10^4},
    \qquad
    C_{\mathrm{MEMR}}[n] = \mathcal{M}^{-1}\big(y[n]\big).
    \label{eq:recurs}
\end{equation}
For a constant $A_{\mathrm{LSR}}$, $y$ reaches 90\% of its final value 230~ms after the delayed target changes (240~ms after the change in $A_{\mathrm{LSR}}$), close to the 232~ms measured by \citet{Ramamoorthy2025ARLT}. The recursion acts on $y$ rather than on $C_{\mathrm{MEMR}}$: because $\mathcal{M}^{-1}$ is steep near the 90~dB~SPL calibration point, a recursion on $C_{\mathrm{MEMR}}$ amplified the brief onset peak of $A_{\mathrm{LSR}}$, so that $C_{\mathrm{MEMR}}$ peaked only 35--40~ms after stimulus onset and then decreased strongly during the ongoing stimulus. Since $\mathcal{M}^{-1}$ is monotonic, $C_{\mathrm{MEMR}}$ now peaks at the same time as $y$.

The fit used $A_{\mathrm{LSR}}$ simulated without feedback, whereas in the closed loop the increase of $K_{sc}$ reduces the cochlear drive and thus $A_{\mathrm{LSR}}$, and $y$ follows its target only through the 100~ms recursion. Eq.~\ref{eq:form} therefore does not give $C_{\mathrm{MEMR}} = 17.3$ for the 90~dB~SPL elicitor in the closed loop. To correct this without changing the shape of the fit, the $A_{\mathrm{LSR}}$ axis was rescaled by a gain $\gamma$, i.e., $T(\gamma A_{\mathrm{LSR}})$. This is equivalent to $\beta \rightarrow \gamma \beta$, $A_0 \rightarrow A_0/\gamma$ and $A_{90} \rightarrow A_{90}/\gamma$, and leaves $T(0) = 0$ and the maximum of $T$ unchanged. $\gamma$ was found iteratively (bracketing followed by a regula falsi search on $\log\gamma$) by running the full model with the 90~dB~SPL elicitor until the peak $C_{\mathrm{MEMR}}$ was within 0.5\% of 17.3, giving $\gamma = 1.541$ (peak 17.31). Because the 100~ms recursion smooths brief peaks in $A_{\mathrm{LSR}}$, this peak is mainly determined by the sustained $A_{\mathrm{LSR}}$ during the elicitor. The complete feedback loop is:

\begin{equation}
\label{eq:memr_system}
\left\{
\begin{aligned}
C_{\mathrm{MEMR}}[n] &= \min\!\big[100,\; \mathcal{M}^{-1}(y[n])\big],\\[6pt]
y[n] &= y[n-1]
  + \frac{1.154\,\big[g(A_{\mathrm{LSR}}[n-D]) - g(0)\big] - y[n-1]}{10^4},
  \quad n\ge 0,\quad D = 10^3,\\[6pt]
g(A_{\mathrm{LSR}}) &= \frac{0.705\ \mathrm{dB}}{1 + \exp\!\big(-7.434\cdot10^{-5}\,(A_{\mathrm{LSR}} - 8.466\cdot10^{4})\big)},\\[6pt]
A_{\mathrm{LSR}}[n] &= \sum_{c=1}^{N_{\mathrm{CF}}}
  \left(\frac{n_{\mathrm{LSR},c}}{W_n}\sum_{m=n-W_n+1}^{n} r_c^{2}[m]\right)^{1/2},
  \quad W_n = \min(10^3,\,n+1),\\[6pt]
y[-1] &= 0,\qquad A_{\mathrm{LSR}}[n]=0 \;\;\text{for}\;\; n<0.
\end{aligned}
\right.
\end{equation}

where $n$ is the sample index ($f_s = 100$~kHz), and $7.434\cdot10^{-5}$~(spikes/s)$^{-1}$ and $8.466\cdot10^{4}$~spikes/s are the calibrated values $\gamma \beta$ and $A_0/\gamma$. During the first 10~ms of a stimulus, no delayed $A_{\mathrm{LSR}}$ exists, so $T(0) = 0$ and $C_{\mathrm{MEMR}} = 1$, i.e., no reflex.

\begin{figure}[h!]
  \centering
  \includegraphics[scale=0.4]{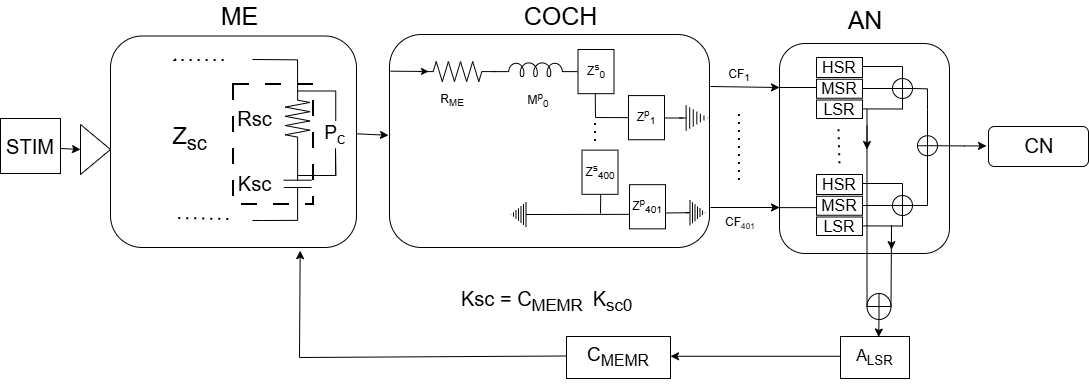}
  \caption{Block diagram of the fully integrated model, showing the cascade from the stimulus (STIM) to the connected ME, cochlear (COCH), AN, and CN. The feedback loop indicates how the LSR fibers and their summed activity over time and CF, defined as LSR activity ($A_{LSR}$), affect the ME system by changing $K_{sc}$. The ME model follows \citet{OConnorPuria2008MiddleEarModelParams} and the cochlear model \citet{verhulstcomputational2018}.}
  \label{fig:Paper_feedback}
\end{figure}

Figure~\ref{fig:Paper_feedback} shows the integrated model and how the feedback loop links the LSR fibers to $K_{sc}$ through $C_{\mathrm{MEMR}}$, so that the state of the system drives $K_{sc}$ dynamically. The time-varying ME filter is implemented in state-space form, which carries the ME state over to the next time step while the filter is updated (\ref{app:ssf}).

\clearpage

\section{Model validation}
\subsection{MEMR response as a function of input level}
\begin{figure}[h!]
  \centering
  \includegraphics[scale=0.3]{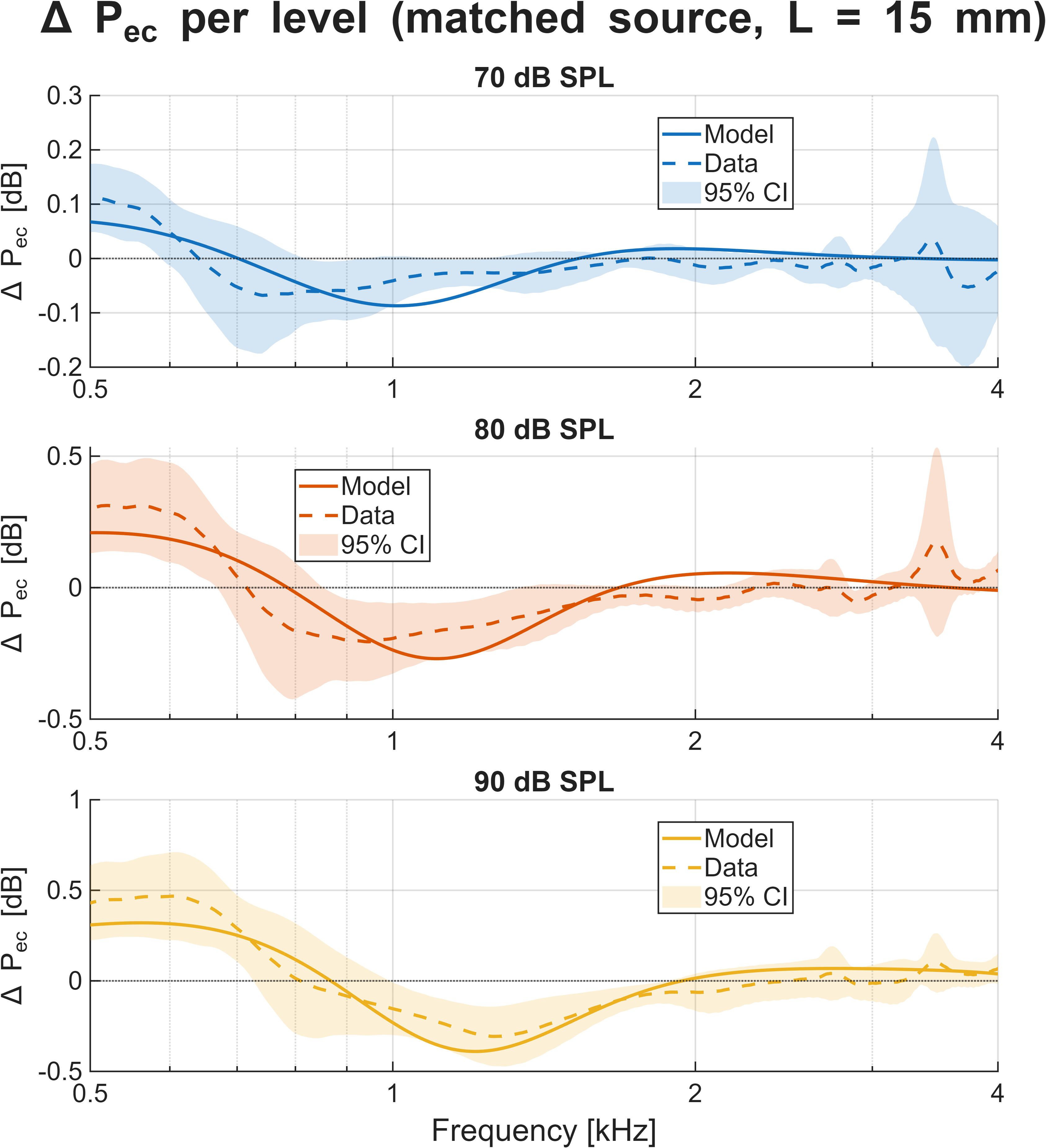}
  \caption{Simulated and measured change in EC pressure ($\Delta P_{\mathrm{ec}}$, dB) between the baseline condition and the condition with a preceding broadband noise MEMR elicitor at different input levels (70, 80, and 90~dB~SPL). Simulations assume a probe source matched to the EC and a probe-to-TM distance of 15~mm (Eq.~\ref{eq:dPec_gamma}). The measured data are the average of a young NH group of 19 individuals \citep{Devolder2026MEMR}.}
  \label{fig:MEMR_refl_level}
\end{figure}

The change in ME impedance ($Z_{ME}$) during MEMR activation was approximated by an increase in the stiffness parameter ($K_{sc}$). This approximation was based on the level-dependent change in EC pressure across frequency. Figure~\ref{fig:MEMR_refl_level} compares simulated and measured $\Delta P_{\mathrm{ec}}$ spectra for the broadband noise elicitor (Section~\ref{subsec:refdata}) at input levels of 70, 80, and 90~dB~SPL. The simulated spectra were obtained with the ME model and Eq.~\ref{eq:dPec_gamma} (matched source, $L = 15$~mm), using for each level the maximum $C_{\mathrm{MEMR}}$ simulated with the fully integrated model for the same elicitor ($C_{\mathrm{MEMR}} = 1.56$, 3.95 and 17.3 at 70, 80 and 90~dB~SPL, respectively; the latter value results from the calibration in Section~\ref{subsec:feedback}). The measured data represent the group average of 19 yNH participants \citep{Devolder2026MEMR}.
\\

The simulations produce the following main features at all three elicitor levels: a positive $\Delta P_{\mathrm{ec}}$ at low frequencies, a zero crossing between about 650 and 870~Hz, a negative lobe around 1~kHz, and a return to approximately zero near 1.8~kHz. The amplitude of both lobes increased with level in the simulations and in the measurements. The simulated low-frequency maximum was about 30\% smaller than the measured one at 80 and 90~dB~SPL (0.21 vs.\ 0.31~dB and 0.32 vs.\ 0.47~dB, respectively), but remained within the 95\% confidence interval of the data, whereas the simulated negative lobe was somewhat deeper than the measured one ($-0.27$ vs.\ $-0.21$~dB at 80~dB~SPL and $-0.39$ vs.\ $-0.31$~dB at 90~dB~SPL). Above 2~kHz, the simulations showed a small positive overshoot (about 0.05~dB), whereas the measured data remained close to zero or slightly negative and showed an additional, noisier peak around 3.7~kHz, where the confidence interval is also widest.
\\

The main difference between simulations and measurements concerns the frequency position of the negative lobe. In the simulations, it changed only slightly with level, because only $K_{sc}$ is scaled: the zero crossing moved from about 870~Hz at 90~dB~SPL to 790 and 700~Hz at 80 and 70~dB~SPL, and the minimum from about 1.2~kHz to 1.1 and 1.0~kHz. In the measurements, the negative lobe moved further to lower frequencies as the level decreased (zero crossings at about 810, 720 and 640~Hz and minima at about 1.26~kHz, 950~Hz and 740~Hz at 90, 80 and 70~dB~SPL, respectively). At 70~dB~SPL, the simulated response was small ($+0.07$~dB at 0.5~kHz and a minimum of $-0.09$~dB near 1~kHz), in line with the small measured response ($+0.11$ and $-0.07$~dB), and it remained within the confidence interval of the data over almost the entire frequency range.

With the mapping derived from the ME model (Eq.~\ref{eq:form}), the overall shape of the $\Delta P_{\mathrm{ec}}$ spectra is reproduced at all three levels, with maxima and minima at comparable frequencies, and the size of the response follows the measured level dependence (Figure~\ref{fig:MEMR_refl_level}). The calibration at 90~dB~SPL determines the absolute value of $C_{\mathrm{MEMR}}$, whereas the lower levels follow from the measured growth function. Calibrating the model at a high input level was considered appropriate because MEMR-induced changes are most pronounced under these conditions. The remaining deviations described above indicate that scaling $K_{sc}$ alone does not capture all MEMR-induced changes of the ME.
\\

Irregular peaks between about 3.5 and 5~kHz are observed in the measured spectra (e.g., maxima of 0.15--0.26~dB around 4.5~kHz) but are absent from the simulated responses at these frequencies. When the frequency range is extended to 10~kHz, however, a similar sharp feature appears in the simulations around 5.4--5.7~kHz (Appendix~\ref{app:supp_10k}). It does not follow from a high-frequency change in ME impedance, but arises near the pressure minimum at the probe ($c/4L \approx 5.7$~kHz for $L = 15$~mm), where the forward and reflected waves nearly cancel, so that a small change in $\Gamma$ produces a large change in $\Delta P_{\mathrm{ec}}$ (Eq.~\ref{eq:dPec_gamma}). The frequency of this feature thus depends on the probe-to-TM distance: a peak at about 4.5~kHz would correspond to $L \approx 19$~mm. Because $L$ differs across ears, part of the measured peaks may reflect this probe-position effect, spread over frequency by averaging across participants, rather than a physiological response. Measurement noise, which is largest in this range, and effects not represented in the model, such as changes in TM mechanics or EC geometry, may contribute as well. For these reasons, \citet{Devolder2026MEMR} restricted their analyses to 0.5--2~kHz.

\subsection{Effect of changing $K_{sc}$ on ME transduction}\label{subsec:Ksc_effect}
\begin{figure}[h!]
  \centering
  \includegraphics[scale=0.3]{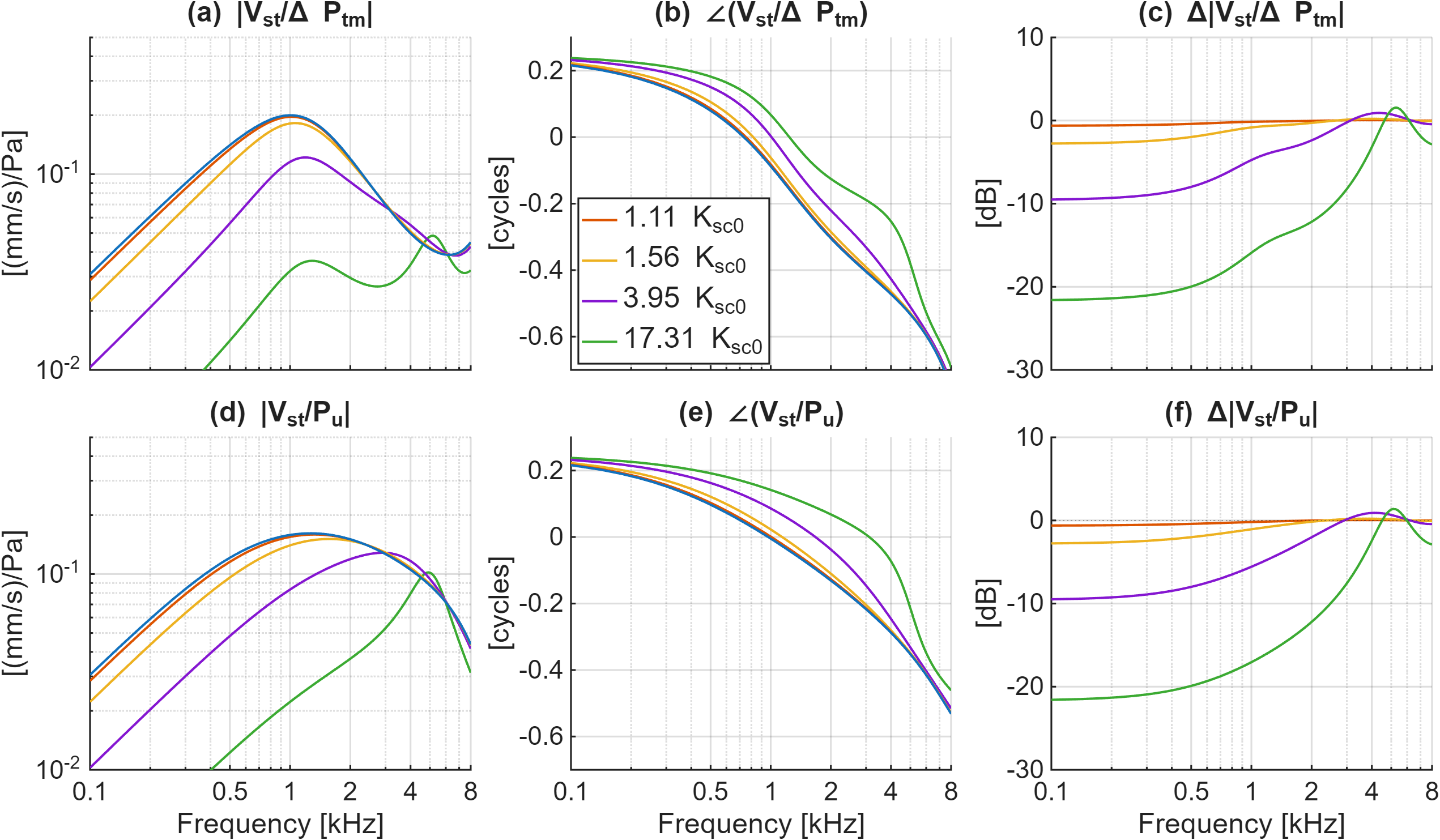}
  \caption{Simulated stapes velocity ($V_{st}$) relative to trans-TM pressure ($\Delta P_{tm}$; a--c) and to umbo pressure ($P_{u}$; d--f) for four values of $K_{sc} = c \cdot K_{sc0}$, with $K_{sc0}$ the initial value. a, d) Magnitude; b, e) phase; c, f) magnitude change relative to the baseline $K_{sc} = K_{sc0}$.}
  \label{fig:Vstapes_Pubmo_allinone_panel}
\end{figure}

MEMR-induced changes in ME impedance are measured as changes in EC pressure; however, to understand how the MEMR affects hearing, it is necessary to examine its impact on ME transduction. Figure~\ref{fig:Vstapes_Pubmo_allinone_panel} illustrates the effect of increasing $K_{sc}$ on the transfer functions $V_{st}/\Delta P_{tm}$ and $V_{st}/P_{u}$. Four stiffness values were simulated—1.11, 1.56, 3.95, and 17.3~$K_{sc0}$—corresponding to the maximum $C_{\mathrm{MEMR}}$ simulated with the fully integrated model for the elicitor at 60, 70, 80, and 90~dB~SPL (see Figure~\ref{fig:MEMR_refl_level} for 70--90~dB~SPL). Although only $V_{st}/P_{u}$ is implemented in the full model, $V_{st}/\Delta P_{tm}$ is included here to illustrate the effect of excluding $\Delta P_{tm}$ on ME transmission.
\\

Figures~\ref{fig:Vstapes_Pubmo_allinone_panel}a, c, d, and f show a consistent attenuation of low-frequency components, which diminishes with frequency and turns into a slight magnitude gain (up to about 1.5~dB) between about 3.5 and 6~kHz. For $C_{\mathrm{MEMR}} = 17.3$ (90~dB~SPL elicitor), the attenuation of $|V_{st}/P_{u}|$ amounts to about 21~dB at 0.2~kHz, 20~dB at 0.5~kHz, 17~dB at 1~kHz and 12~dB at 2~kHz; for $C_{\mathrm{MEMR}} = 3.95$ (80~dB~SPL), it is 9~dB at 0.2~kHz, 8~dB at 0.5~kHz and 6~dB at 1~kHz, and for $C_{\mathrm{MEMR}} = 1.56$ (70~dB~SPL) 3, 2 and 1~dB, whereas the attenuation for 60~dB~SPL ($C_{\mathrm{MEMR}} = 1.11$) remains below 1~dB. While $V_{st}/P_{u}$ and $V_{st}/\Delta P_{tm}$ differ in absolute shape (a vs. d), their relative changes across frequency (c vs. f) are highly similar. The phase responses (b, e) shift with increasing $K_{sc}$, most clearly for the two largest values.

\clearpage

Because the TM is not included in the fully integrated model, this similarity is essential. It indicates that $V_{st}/\Delta P_{tm}$ and $V_{st}/P_{u}$ can be used interchangeably to estimate MEMR-induced effects on sound transmission, assuming the acoustic characteristics of the TM are kept constant.
\\

\begin{figure}[h!]
  \centering
  \includegraphics[scale=0.7]{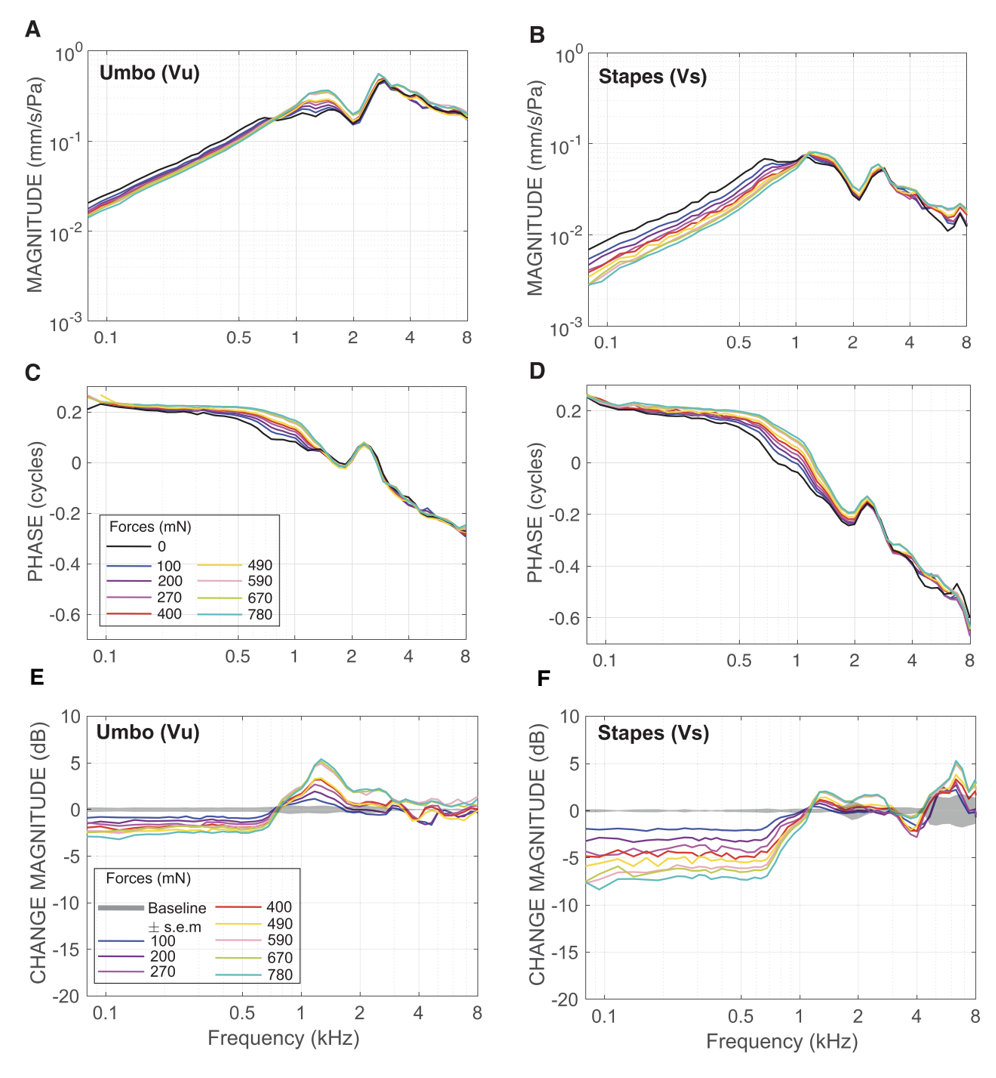}
  \caption{Umbo ($V_u$) and stapes ($V_s = V_{st}$) velocity normalized by $P_{ec}$, measured in a temporal bone for several stapedius pull forces (legend in E) and a zero-pull baseline. A, B) Magnitude; C, D) phase; E, F) magnitude change relative to the mean baseline, with the baseline s.e.m. (n = 7) shaded grey. Reproduced from \citet{Cho2023}.}
  \label{fig:Puria_measurents}
\end{figure}

To validate the predicted effect of $K_{sc}$ on stapes velocity ($V_{st}$), the simulations in Figure~\ref{fig:Vstapes_Pubmo_allinone_panel} can be compared to the experimental measurements reported by \cite{Cho2023}, shown in Figure~\ref{fig:Puria_measurents}. The simulated transfer functions do not exhibit the frequency-dependent peaks and troughs that are observed in the measurements. These may arise from individual variations in EC or ME geometry, as the measurements were obtained from a single temporal bone, whereas the model represents an idealized, generalized ME configuration.
\\

A central requirement of the framework is that MEMR-induced modulation of $K_{sc}$ produces physiologically plausible changes in stapes motion, because the stapes provides the mechanical interface through which the ME influences cochlear input.
\\

Despite quantitative differences, the qualitative effects of stapedius contraction are consistent between the simulations and measurements. The stapes velocity magnitude ($V_{st}$, denoted as $V_s$ in Figure~\ref{fig:Puria_measurents}) is reduced most at low frequencies, and the reduction becomes smaller toward higher frequencies. This trend is evident in both the model (Figure~\ref{fig:Vstapes_Pubmo_allinone_panel}d) and the experimental data (Figure~\ref{fig:Puria_measurents}B). In the simulations, the magnitude reduction remains nearly constant up to approximately 0.7~kHz, decreases gradually above this frequency and approaches 0~dB around 3--3.5~kHz (Figure~\ref{fig:Vstapes_Pubmo_allinone_panel}f). In the measurements, it approaches 0~dB already around 1~kHz (Figure~\ref{fig:Puria_measurents}F). This behavior is consistent with the hypothesis that the MEMR may improve speech perception in low-frequency background noise by attenuating low-frequency energy that could otherwise mask higher-frequency components \citep{Liden1964StapediusSpeech}.
\\

The simulated attenuation is thus larger above 1~kHz and extends to higher frequencies than in the measurements, where stapedius pulls affected $|V_{st}|$ mainly below about 1~kHz and had virtually no effect above 2~kHz (Figure~\ref{fig:Puria_measurents}F; \citealp{Cho2023}). This difference is consistent with the large stiffness change that follows from the matched-source calibration (Section~\ref{subsec:disc_approx}), although the applied forces in the temporal-bone measurements cannot be mapped directly onto $C_{\mathrm{MEMR}}$. The phase shifts with increasing $K_{sc}$ in the simulations (Figure~\ref{fig:Vstapes_Pubmo_allinone_panel}b, e), whereas it is only marginally affected by the applied AL force in the measurements (Figure~\ref{fig:Puria_measurents}D). Together, these results indicate that the MEMR-induced modulation of $K_{sc}$ produces a frequency-dependent change in stapes motion that qualitatively agrees with the experimentally observed effect of stapedius contraction.

\clearpage
\subsection{BM response changes}
\subsubsection{Pure tones}
\begin{figure}[h!]
  \centering
  \includegraphics[scale=0.3]{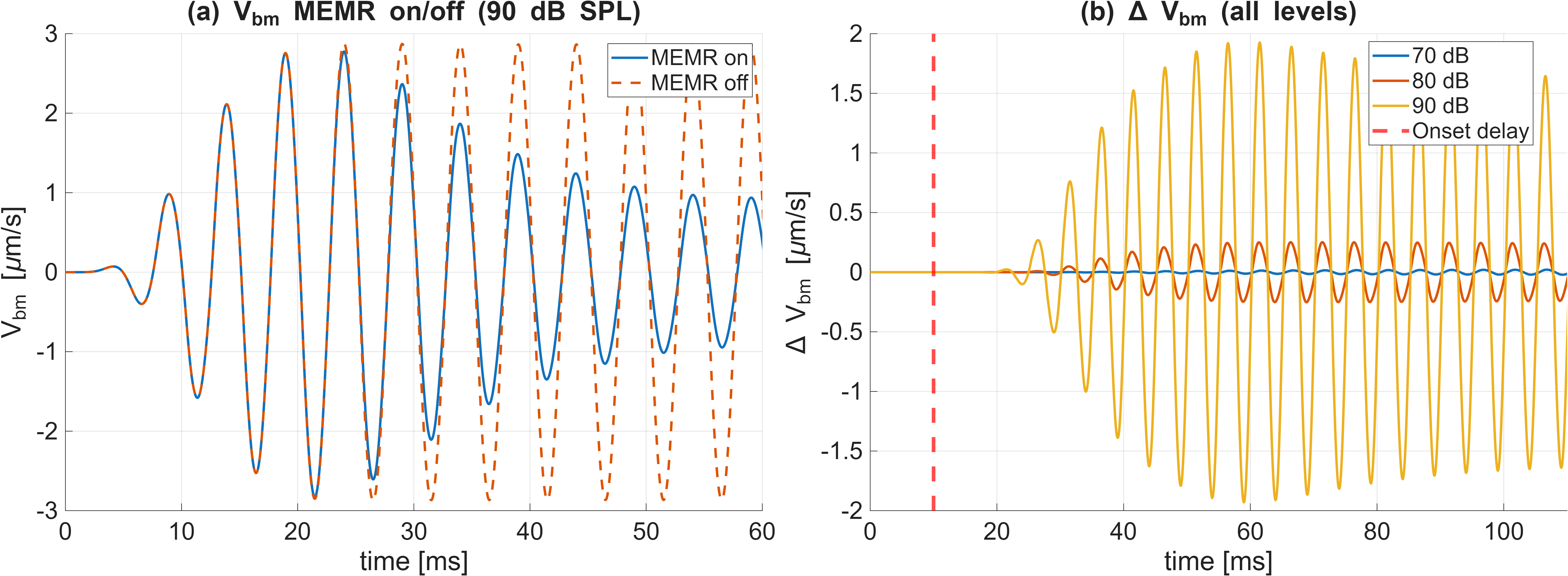}
  \caption{a) BM velocity ($V_{BM}$) with the MEMR turned on and off, for a 200 Hz and 90 dB SPL pure tone at a cochlear section with a corresponding CF. b) Difference in $V_{BM}$ ($\Delta V_{BM}$) at the same cochlear section and the same frequency at 70, 80, and 90 dB SPL for a cochlear model with and without an MEMR. The onset delay of the MEMR found in the literature \citep{Liden1964StapediusSpeech} is plotted as well.}
  \label{fig:MEMR_coch_response_allinone}
\end{figure}

Pure-tone stimuli provide the most direct means of characterizing the frequency dependence of the MEMR effect on the cochlear response. Figure~\ref{fig:MEMR_coch_response_allinone} shows the BM response to a 200~Hz pure tone, evaluated at the cochlear location with a CF of 200~Hz. This condition was chosen for two reasons. First, at high stimulus levels the tone itself is sufficient to elicit the MEMR, so no separate contralateral or ipsilateral elicitor is required. Second, the low CF falls within the frequency range where MEMR-induced attenuation of middle-ear transmission is greatest. Pure-tone stimulation also allows the temporal dynamics of the MEMR effect to be examined. The vertical dashed line in Figure~\ref{fig:MEMR_coch_response_allinone}b marks the onset latency of stapedius muscle contraction reported by \citet{Liden1964StapediusSpeech}. We define the time to maximum contraction as the time after stimulus onset at which $C_{\mathrm{MEMR}}$ reaches its maximum. In the simulations, $C_{\mathrm{MEMR}}$ reached a maximum of 1.12 at 183~ms for 70~dB~SPL, 1.98 at 65~ms for 80~dB~SPL, and 9.00 at 54~ms for 90~dB~SPL. At 80 and 90~dB~SPL, $C_{\mathrm{MEMR}}$ then decreased during the ongoing stimulus (to 1.47 and 2.78 at the end of the 500~ms tone). At 70~dB~SPL, the MEMR is barely activated, consistent with the very small $\Delta V_{\mathrm{bm}}$ at this level. At 90~dB~SPL, the BM velocity at the 200~Hz section is reduced by more than half within about 20~ms after the onset of the contraction (Figure~\ref{fig:MEMR_coch_response_allinone}a).
\\

\clearpage


\subsubsection{Noise and response decay}
\begin{figure}[h!]
  \centering
   \includegraphics[scale=0.35]{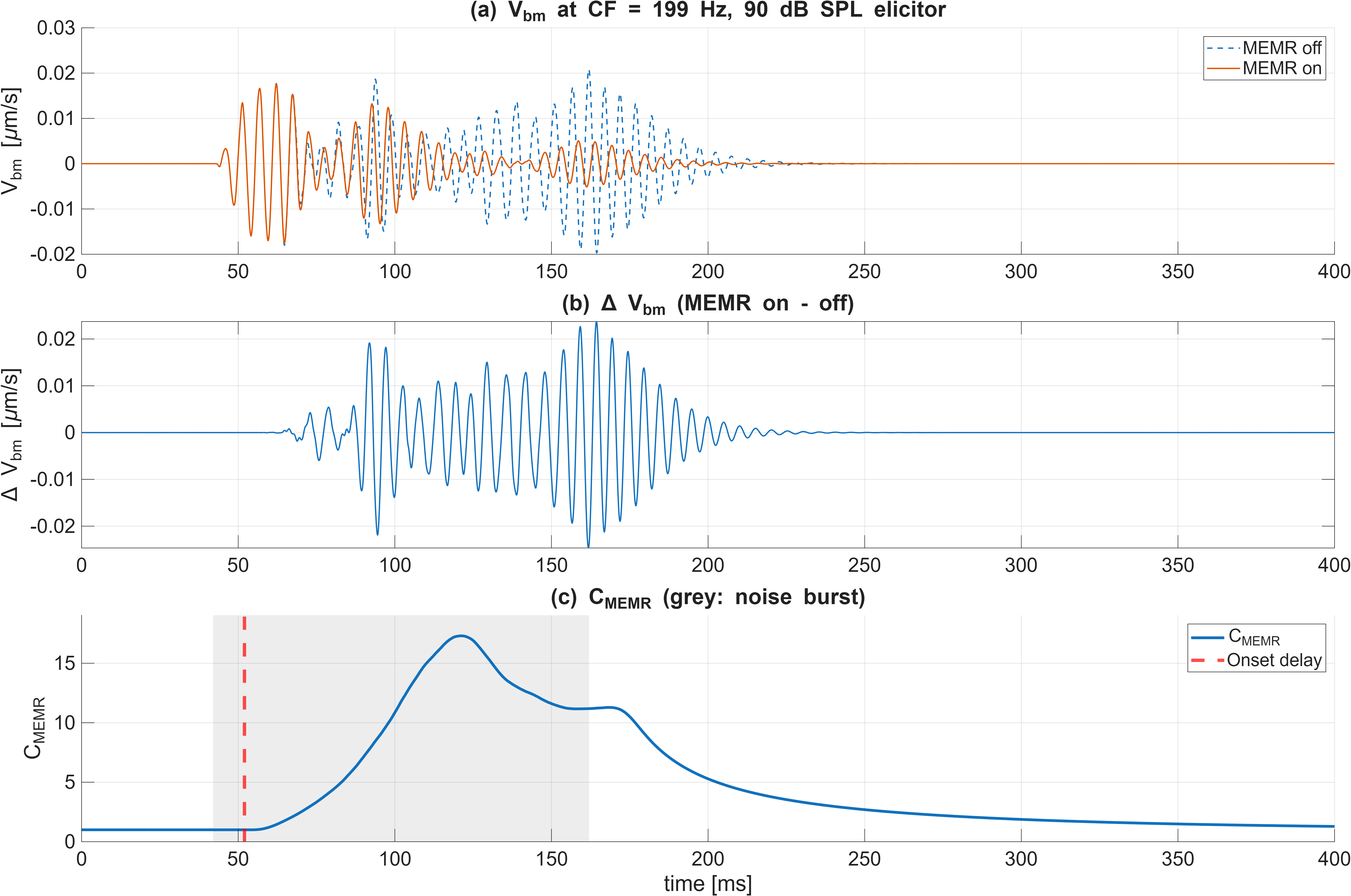}
  \caption{a) BM velocity ($V_{BM}$) with the MEMR turned on and off, for the MEMR elicitor at 90 dB SPL at a cochlear section with CF = 200 Hz. b) Difference in $V_{BM}$ ($\Delta V_{BM}$) at the same cochlear section and the same input (90 dB SPL) for a cochlear model with and without an MEMR. c) Time response of the MEMR factor ($C_{MEMR}$) for the MEMR elicitor; the grey area marks the noise burst and the dashed line the onset delay of the MEMR found in the literature, 10~ms after elicitor onset \citep{Liden1964StapediusSpeech}.}
  \label{fig:MEMR_all_in_one_diffs}
\end{figure}

To evaluate how the MEMR influences cochlear mechanics for more complex stimuli, the model was also stimulated with broadband noise, which is a well-known elicitor type for the MEMR. Figure~\ref{fig:MEMR_all_in_one_diffs} shows the effect of MEMR activation on BM velocity ($V_{BM}$) at a cochlear section with a CF of 200~Hz, comparing simulations with and without MEMR. Figure~\ref{fig:MEMR_all_in_one_diffs}a illustrates the $V_{BM}$ waveforms for a noise stimulus (the MEMR elicitor) at 90~dB~SPL, with and without MEMR activation, demonstrating a clear attenuation in BM velocity when the reflex is engaged. Panel~(b) shows the corresponding difference signal ($\Delta V_{BM}$) at the same level, quantifying the MEMR-induced reduction in BM velocity. Panel~(c) presents how $C_{MEMR}$ evolves over time for the presented elicitor, also illustrating the decay at the elicitor offset. The vertical dashed line marks the onset delay of approximately 10~ms after elicitor onset reported in the literature \citep{Liden1964StapediusSpeech}; $C_{MEMR}$ starts to increase shortly after this moment. $C_{MEMR}$ reaches its maximum of 17.3 about 79~ms after the onset of the noise burst and then decreases to about 11 during the remainder of the burst, as the MEMR itself reduces the cochlear drive. Over the last 60~ms of the burst, the root-mean-square BM velocity at the 200~Hz section is 8.7~dB lower with than without MEMR.

The influence of ME transmission on cochlear mechanics determines how the MEMR affects speech-in-noise perception and how SNHL alters this process. The onset of the MEMR is best seen in $C_{\mathrm{MEMR}}$ itself (Figure~\ref{fig:MEMR_all_in_one_diffs}c). In the model, the delay of 10~ms is imposed between $A_{\mathrm{LSR}}$ and $C_{\mathrm{MEMR}}$, and the LSR response itself starts a few ms after stimulus onset, so that the simulated onset lies slightly later than 10~ms: $C_{\mathrm{MEMR}}$ exceeds 1.001 (a 0.1\% increase in $K_{sc}$) about 12~ms after the onset of the 90~dB~SPL noise burst, and 15, 17 and 22~ms after the onset of the 200~Hz tone at 90, 80 and 70~dB~SPL, respectively. In the BM velocity, the effect becomes visible only later still, about 20~ms after onset of the 90~dB~SPL tone (Figure~\ref{fig:MEMR_coch_response_allinone}b), because $C_{\mathrm{MEMR}}$ initially increases slowly and a small increase in stiffness hardly changes $V_{BM}$ at 200~Hz. Of the simulated times to maximum contraction, only the value at 70~dB~SPL (183~ms) is consistent with the reported delay to maximal contraction of 100~ms or more \citep{Liden1964StapediusSpeech}. MEMR latency and time-dependent effects vary with stimulus characteristics such as frequency content and input level, and the reflex becomes faster with increasing level \citep{ruthacoustic1976}. Although the delay and the time constant of the feedback loop are fixed, the model reproduces this trend qualitatively, because the strong attenuation at high levels reduces $A_{\mathrm{LSR}}$ and thereby limits the build-up of the reflex strength. At 80 and 90~dB~SPL this effect is, however, so strong that the maximum is reached earlier than reported, and that $C_{\mathrm{MEMR}}$ decreases considerably during the ongoing tone. This reflects the large stiffness change that follows from the matched-source calibration (Section~\ref{subsec:disc_approx}), combined with a feedback loop that has no explicit dynamics of the stapedius muscle itself. A level-dependent time constant, or a more biophysical model of the intermediate neurons between the LSR fibers and the stapedius and of the muscle contraction, could improve the temporal behavior in future work. The modeled times to maximum are also shorter than the maximally $\sim$232~ms for a 500 Hz pure tone reported by \cite{Ramamoorthy2025ARLT}. This comparison is, however, limited: their elicitors were only 10~dB above threshold, whereas ours were presented at 70--90~dB~SPL, and higher levels shorten the time to maximum.  
\\

Further simulations and measurements with other, more complex sound stimuli are needed to assess the model’s ability to capture the effects of the MEMR on sound processing. Ideally, in-vivo $V_{st}$ measurements would be available. Unfortunately, this is impossible in humans, and even in animals anesthesia would be required, which could suppress the MEMR. Nonetheless, invasive animal data in combination with a computational animal model could help to verify the link between ANF responses and MEMR activation. This link is key to understanding the relation between CS, the MEMR, and speech-in-noise perception.

\subsection{Growth curves}
Traditionally, MEMR responses have been characterized by calculating the change in absorbed power in a certain frequency band as a function of elicitor level, and thus constructing a growth curve. We simulated MEMR growth curves following the protocol of \cite{bharadwajcrossspeciesnodate}, for broadband (BB, 0.5--8~kHz) and high-pass (HP, 3--8~kHz) noise elicitors at 34--88~dB~SPL in 6~dB steps. The elicitors were generated as in the original acquisition software of \cite{bharadwajcrossspeciesnodate} (SNAPacoustics, \texttt{makeEqExNoiseFFT}): noise with a random phase and a magnitude spectrum proportional to $(f/f_{\mathrm{min}})^{-0.65}$ between the band edges, i.e., a roll-off of $-3.9$~dB/octave that yields an approximately flat cochlear excitation pattern, with 5~ms on- and offset ramps. To keep the timing consistent with the elicitor used to calibrate $C_{\mathrm{MEMR}}$ (Section~\ref{subsec:feedback}), each elicitor was presented as a single 120~ms noise burst with the same onset, duration and total stimulus length as the calibration elicitor, and its level was defined in the same way. This differs from the measurement paradigm of \cite{bharadwajcrossspeciesnodate}, in which seven clicks alternated with six 120~ms elicitors and the immittance change was averaged over clicks 2--7, measured about 14~ms after each elicitor offset; the build-up of the reflex across repeated elicitors and its decay before each click are therefore not represented in the simulations. For each elicitor and level, the fully integrated model was run and the maximum $C_{\mathrm{MEMR}}$ during the elicitor was determined. This value was applied to $K_{sc}$ in the ME model (Section~\ref{subsec:memr-reflections}), from which the change in absorbed power, $10\log_{10}\!\big[(1-|\Gamma(f;C_{\mathrm{MEMR}})|^2)/(1-|\Gamma(f;1)|^2)\big]$, was computed. As in \cite{bharadwajcrossspeciesnodate}, the absolute value of this change was averaged over 0.5--2~kHz, and the growth curves were baseline-corrected by subtracting the mean of the 34 and 40~dB values. Because the measurements were obtained with a different probe, calibration and participant group, the growth curves are shown both in absolute terms and normalized to their own BB value at 88~dB, so that their shapes and the relative size of the HP response can be compared.
\\

\begin{figure}[h!]
  \centering
   \includegraphics[width=1\linewidth]{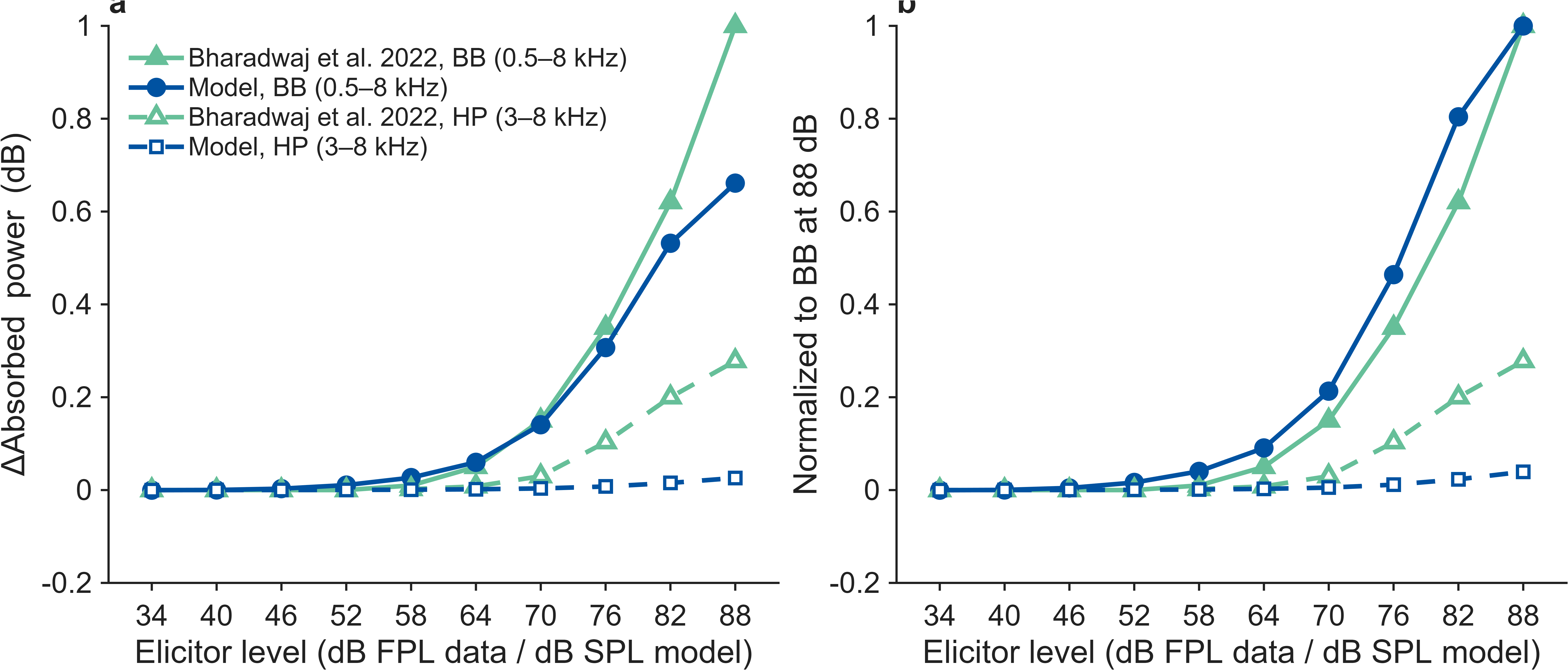}
  \caption{Normalized wideband MEMR growth curves for broadband (BB, 0.5--8~kHz) and high-pass (HP, 3--8~kHz) noise elicitors. Data: change in absorbed power averaged over 0.5--2~kHz \citep{bharadwajcrossspeciesnodate}. Model: change in absorbed power over 0.5--2~kHz computed with the ME model for the maximum $C_{\mathrm{MEMR}}$ simulated for each elicitor and level. Both growth curves were baseline-corrected (mean of 34 and 40~dB); a) absolute values, b) normalized to their own BB value at 88~dB. Elicitor levels are in dB forward pressure level (FPL) for the measurements and in dB SPL for the simulations.}
  \label{fig:growth_curve}
\end{figure}

Figure~\ref{fig:growth_curve} shows the absolute (a) and normalized (b) growth curves. For the BB elicitor, the simulated change in absorbed power closely follows the measured one up to 76~dB (e.g., 0.14 vs.\ 0.15~dB at 70~dB and 0.31 vs.\ 0.35~dB at 76~dB), but grows less at the highest levels (0.53 vs.\ 0.62~dB at 82~dB and 0.66 vs.\ 1.00~dB at 88~dB). The absolute magnitudes are thus of the same order as in the measurements, although these were obtained with a different probe and participant group. After normalization to the response at 88~dB, the simulated BB curve has the same accelerating shape as the measured curve, but rises at somewhat lower levels: the simulated response becomes visible from about 52~dB, whereas the measured response starts to grow from about 58~dB, and over the steep part of the curves (64--82~dB) the normalized simulated curve is shifted by about 3--4~dB toward lower levels. This shift partly reflects the weaker growth of the simulated response between 82 and 88~dB. For the HP elicitor, the measured MEMR reaches about 28\% of the BB response at 88~dB, whereas the simulated HP response remains close to zero and reaches only about 4\% of the BB response at 88~dB ($C_{\mathrm{MEMR}} = 1.15$, compared with 24.4 for the BB elicitor), i.e., the growth for the HP elicitor is strongly underestimated by the model. $C_{\mathrm{MEMR}}$ for the BB elicitor at 88~dB exceeds the 17.3 of the calibration elicitor at 90~dB~SPL because the two noises differ in spectrum and waveform; owing to the saturation of the response with $C_{\mathrm{MEMR}}$, this corresponds to only a small difference in the MEMR response.

For the BB elicitor, the model reproduces the accelerating growth of the measured curve and, up to 76~dB, also its absolute magnitude in dB of absorbed power. This agreement is notable because the change in absorbed power does not depend on the probe source or the probe-to-TM distance (for a uniform, lossless EC), and thus provides a check of the matched-source calibration that is independent of these assumptions. The strongly underestimated HP response indicates that the contribution of high-CF LSR fibers to $A_{\mathrm{LSR}}$ is underestimated. In the present model, $A_{\mathrm{LSR}}$ sums the LSR activity across CFs weighted only by the number of LSR fibers per channel. This number is nearly constant across CF (2.4--2.8 fibers, Figure~\ref{fig:ANF_dist}), so the fiber distribution itself does not underweight the high-CF channels; the weaker contribution of these channels must therefore arise from a weaker LSR drive at high CFs. Differences in high-frequency ME transmission may also contribute. Assigning CF-dependent weights to the channels in $A_{\mathrm{LSR}}$, constrained by the HP growth curve, could be a future step.

\clearpage
\subsection{Simulated effects of SNHL on the MEMR}

\begin{figure}[h!]
  \centering
  \includegraphics[scale=0.4]{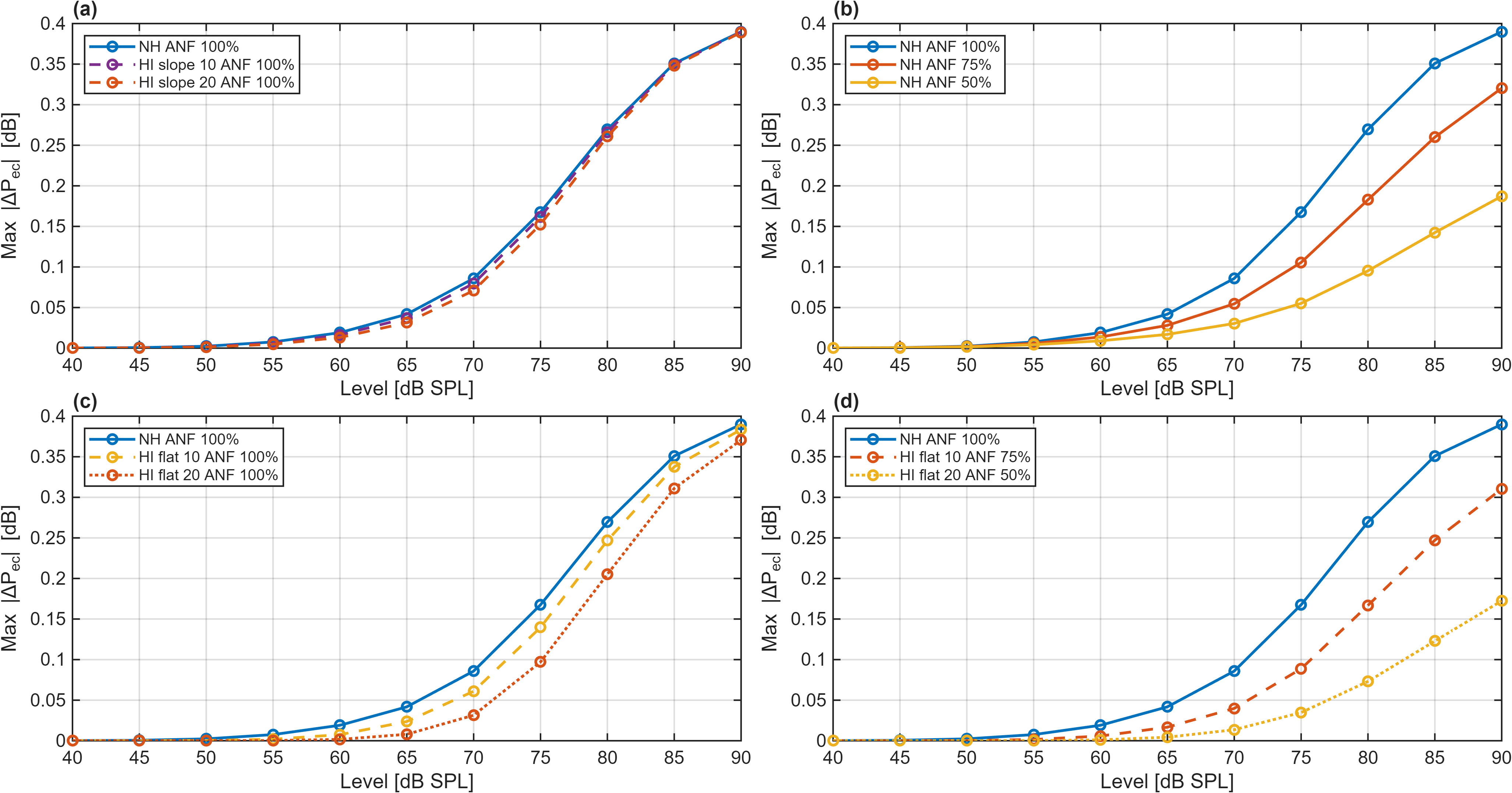}
  \caption{Simulated maximum $|\Delta P_{\mathrm{ec}}|$ across frequency [dB] (matched source, probe-to-TM distance 15~mm) as a function of input level for a broadband noise MEMR elicitor for different SNHL types. a) OHC damage profiles with no HL up to 1~kHz, and then a slope up to 10 or 20 dB HL between 1 and 8 kHz.  b) No OHC damage with 100\%, 75\% or 50\% survival of LSR fibers.
 c) OHC damage profiles of 10 and 20 dB HL across all frequencies and 100\% LSR survival. d) HL profiles of 10 and 20 dB across all frequencies combined with 75\% and 50\% LSR survival, respectively.}
  \label{fig:MEMR_patho_allinone}
\end{figure}

The 1-D TL cochlear and AN model enables the simulation of specific SNHL pathologies. To evaluate how these pathologies affect MEMR behavior in the integrated model, Figure~\ref{fig:MEMR_patho_allinone} shows the maximum $|\Delta P_{\mathrm{ec}}|$ across frequency [dB] (matched source, $L = 15$~mm) as a function of input level for two simulated conditions: reduced LSR ANF survival and OHC damage. To compare the onset of the growth functions, we use the level at which the maximum $|\Delta P_{\mathrm{ec}}|$ exceeds 0.02~dB (approximately 60.2~dB~SPL for NH).
\\

For sloping HL profiles, with no HL up to 1~kHz and 10 or 20~dB~HL at 8~kHz, the growth function is nearly unchanged (Figure~\ref{fig:MEMR_patho_allinone}a): the onset increases by only 0.7 and 1.7~dB (determined by linear interpolation), the maximum $|\Delta P_{\mathrm{ec}}|$ is slightly reduced between 60 and 80~dB~SPL (e.g., 0.080 and 0.071 instead of 0.086~dB at 70~dB~SPL), and it is unaffected at 90~dB~SPL. For flat HL profiles, the growth function shifts to higher levels (Figure~\ref{fig:MEMR_patho_allinone}c): the onset increases by approximately 3.7~dB for a 10~dB~HL loss and 7.4~dB for a 20~dB~HL loss. At high levels, however, the curves converge, and the maximum $|\Delta P_{\mathrm{ec}}|$ at 90~dB~SPL is reduced by only 2--5\% (0.384 and 0.371 instead of 0.390~dB). This convergence is reinforced by the saturation of $\Delta P_{\mathrm{ec}}$ with $C_{\mathrm{MEMR}}$: although $C_{\mathrm{MEMR}}$ at 90~dB~SPL is clearly lower for the 20~dB~HL loss than for NH (10.4 vs.\ 17.3), the resulting EC pressure change differs by only 5\%.
\\

Loss of LSR fibers reduces the maximum $|\Delta P_{\mathrm{ec}}|$ at all levels above the onset and reduces the growth function (Figure~\ref{fig:MEMR_patho_allinone}b). At 90~dB~SPL, the maximum $|\Delta P_{\mathrm{ec}}|$ decreases from 0.390 to 0.320~dB ($-18\%$) for 75\% LSR survival and to 0.187~dB ($-52\%$) for 50\% survival. The relative reduction is larger at intermediate levels; at 75~dB~SPL, for example, it amounts to $-37\%$ and $-67\%$, respectively. The reduction is therefore not proportional to the LSR loss. This is expected, because the number of LSR fibers enters $A_{\mathrm{LSR}}$ through a square root (Eq.~\ref{eq:ALSR}), and $C_{\mathrm{MEMR}}$ is a nonlinear function of $A_{\mathrm{LSR}}$ (Eq.~\ref{eq:form}). In addition, LSR loss shifts the onset of the growth function to higher levels, by approximately 2.0 and 5.9~dB for 75\% and 50\% survival, respectively.
\\

The combined effects of OHC damage and LSR fiber loss are shown in Figure~\ref{fig:MEMR_patho_allinone}d. The maximum $|\Delta P_{\mathrm{ec}}|$ at 90~dB~SPL is mainly determined by the LSR survival (0.310 and 0.172~dB, close to the values for LSR loss alone), whereas the onset shifts are larger than for either type of damage alone (approximately 5.5~dB for 10~dB~HL with 75\% LSR survival and 11.3~dB for 20~dB~HL with 50\% LSR survival), indicating that both effects accumulate.

It is known that SNHL impacts MEMR functionality \citep{Keefe2016}. As our goal is to correctly capture the link between SNHL, stapedial contraction, and cochlear function, it is important to compare the effects of OHC loss and LSR fiber loss in the simulations and how these effects compare to measurements. In the model, both LSR fiber loss and flat OHC loss shift the onset of the growth function, but only LSR loss substantially reduces the maximum at 90~dB~SPL. The magnitude at high elicitor levels thus distinguishes LSR fiber loss from OHC loss, whereas the onset (threshold) does not.
\\

OHC loss restricted to frequencies above 1~kHz had almost no effect on the simulated MEMR. This is consistent with the small contribution of high-CF channels to $A_{\mathrm{LSR}}$ in the present model, which also underlies the shallow HP growth curve. The model may therefore underestimate the effect of high-frequency HL on the MEMR.
\\

\begin{figure}[h!]
  \centering
  \includegraphics[scale=0.5]{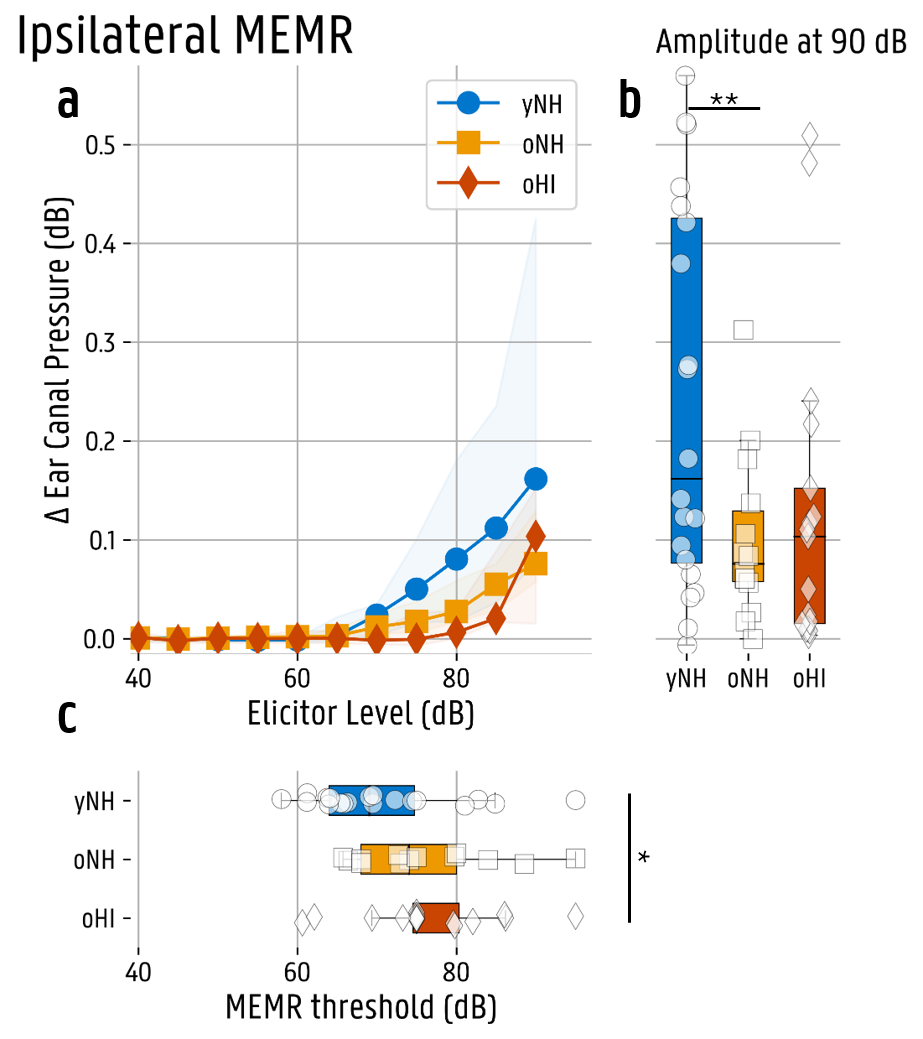}
  \caption{Ipsilateral and contralateral MEMR outcomes of the three test groups: yNH (N=19), oNH (N=11), oHI (N=13). (a) Median ipsilateral MEMR growth function with interquartile range (IQR) shading. (b) Boxplots of ipsilateral EC pressure change at 90 dB SPL elicitor level. (c) Boxplots of ipsilateral MEMR thresholds. *p < .05; **p < .01; ***p < .001. Data and figure from \cite{Devolder2026MEMR}.}
  \label{fig:Pauline_MEMR_data}
\end{figure}

These findings are partly consistent with the differences in MEMR measurements between the yNH, oNH, and oHI groups (Figure~\ref{fig:Pauline_MEMR_data}). Both older groups have a lower maximum $\Delta$ EC pressure, which in the model is characteristic of a reduced number of LSR fibers. Furthermore, the oHI group has an increased MEMR threshold, consistent with the onset shift caused by OHC loss. The oNH group, however, does not show an increased threshold, whereas the model predicts that LSR loss alone also raises the threshold. For moderate LSR loss this predicted shift is small (approximately 2.0~dB for 25\% loss), and it may not be resolved given the variability of the measured thresholds. 
\\

The model therefore suggests that hearing devices, by compensating for OHC loss, could shift the MEMR threshold back to lower input levels, but that they cannot compensate for the loss of LSR fibers and thus cannot restore the growth of the MEMR magnitude with input level, nor the part of the threshold shift caused by LSR loss. If the MEMR contributes to speech-in-noise perception, these results further suggest that individuals with OHC loss would show only a modest MEMR-related reduction in speech-in-noise perception at high noise levels, whereas individuals with CS, particularly those with preferential loss of LSR fibers, would show progressively poorer performance relative to NH, non-synaptopathic individuals as the noise level increases, most clearly for low-frequency noise. These are hypotheses that follow from the simulated MEMR strength; speech-in-noise performance itself was not simulated here and should be tested in future work. However, these predictions depend on the assumption that the MEMR is driven by LSR fiber activation (Section~\ref{subsec:disc_LSR}).

\clearpage
\section{General discussion}


\subsection{LSR fibers as drivers of the MEMR}\label{subsec:disc_LSR}

In our approach, the MEMR is assumed to be driven by activation of LSR ANFs. This assumption is motivated by indirect evidence suggesting that LSR fibers contribute strongly, but not necessarily exclusively, to the afferent drive of the MEMR \citep{bharadwajcrossspeciesnodate}. Importantly, the contribution of different ANF populations can readily be modified within the present modeling framework. Future work could use a combination of different MEMR elicitors and corresponding responses to refine the model by assigning separate weights to different ANF populations. This would also allow different hypotheses regarding the relative contribution of different fiber populations to MEMR activation to be tested. Alternatively, the model could be used in reverse to estimate the distribution of LSR fibers across CF from an MEMR recording.


\subsection{ME model selection and MEMR-induced stiffness changes}

The goal of this framework is to integrate an ME model as a filter in a cochlear/AN model to describe the feedback loop between these systems through MEMR-induced changes in ME mechanics. To this end, an ME model is required in which the mechanical parameters can be mapped unambiguously to specific anatomical structures. This is not true for all ME models: in the model of \citet{Merchant2021OME}, for example, the ME impedance is represented by three parallel lumped branches whose parameters are not uniquely assigned to anatomical structures, so a change in one parameter cannot be interpreted as a change in a particular component.
\\

By contrast, the model described in \citet{OConnorPuria2008MiddleEarModelParams} provides a more explicit correspondence between mechanical parameters and anatomical structures and was therefore selected for the present framework. In our approach, stapedius contraction is represented through modulation of the stapes--cochlear stiffness, $K_{sc}$. This parameter therefore provides a direct mechanical connection between MEMR activation and the resulting change in ME transmission.
\\

The idea of representing the stapedius contraction in an electrical network model of the ME is not new. \citet{Moller1961} fit an electrical analog of the human ME to input-impedance measurements with and without stapedius contraction, representing the contraction by blocking the stapes. The present approach differs in three respects: the contraction is a graded stiffness increase rather than a complete block, so that partial contractions can be described; the TM is modeled as a transmission line and the ossicular joints are separated; and the ME model is coupled to the cochlear and AN model in the time domain, so that the degree of contraction follows from the simulated LSR activity. \citet{Moller1961} also suggested that contraction may change the vibration mode of the stapes, an effect not captured by scaling a single stiffness.


\subsection{MEMR-induced changes in EC pressure}

With a single $K_{sc}$ value fit at 90~dB~SPL (Figure~\ref{fig:optKsc}), it was not possible to reproduce both the peak and the trough simultaneously. By optimizing the overall RMSE, greater emphasis was therefore placed on capturing the general shape of the pressure change rather than reproducing the exact extrema. The resulting fit demonstrates that the overall spectral pattern was well approximated by varying $K_{sc}$, supporting the use of stiffness modulation as the mechanism through which MEMR activation is introduced into the ME model.
\\

To reduce model complexity, the contribution of the MEC impedance, $Z_{\mathrm{cav}}$, was neglected in the main model. As a sensitivity check, $C_{\mathrm{MEMR}}$ was recalculated using
\[
Z_{\mathrm{tm}} = Z_{\mathrm{tmoc}} + Z_{\mathrm{cav}},
\]
with $Z_{\mathrm{cav}}$ formulated according to \citet{Voss2000Earphones}. Including the cavity impedance yielded $C_{\mathrm{MEMR}} = 8.0$ (weighted RMSE 0.119~dB), compared with $C_{\mathrm{MEMR}} = 17.3$ (0.089~dB) obtained when $Z_{\mathrm{cav}}$ was omitted. With the reflectance interpretation, the same check gave only a small change (2.44 vs.\ 2.33). The larger sensitivity of the matched-source calibration follows from the saturation of $\Delta P_{\mathrm{ec}}$ with $C_{\mathrm{MEMR}}$ (Section~\ref{subsec:feedback}): because the RMSE profile is flat above $C_{\mathrm{MEMR}} \approx 10$, small changes in the model shift the optimum considerably. Neglecting $Z_{\mathrm{cav}}$ thus mainly adds to the uncertainty in the absolute value of $C_{\mathrm{MEMR}}$ discussed in Section~\ref{subsec:disc_approx}, while the fit without cavity describes the data better.
\\

Our human data do not reach saturation, because this would require unacceptably high input levels. The saturation of the logistic (Eq.~\ref{eq:logistic}), and thereby the behavior of the model above 90~dB~SPL, where $C_{\mathrm{MEMR}}$ quickly reaches its upper limit of 100, is therefore an extrapolation and should be interpreted with caution; the midpoint of the logistic even lies beyond the largest $A_{\mathrm{LSR}}$ used in the fit. Deriving the mapping to $C_{\mathrm{MEMR}}$ from the ME model itself (Eq.~\ref{eq:form}) was essential: with a stiffness increase simply proportional to the growth in dB, the model overestimated the MEMR response at 70~dB~SPL by about a factor of five.
\\

\subsection{EC pressure versus reflectance: limitations and future work}\label{subsec:disc_approx}

The model was calibrated by comparing the simulated with the measured change in EC pressure at the probe, $\Delta P_{\mathrm{ec}}$, assuming a probe source matched to the EC and a probe-to-TM distance of $L = 15$~mm (Eq.~\ref{eq:dPec_gamma}). The probe microphone records the sum of the incident and reflected waves, so $\Delta P_{\mathrm{ec}}$ depends not only on the MEMR-induced change in $Z_{ME}$, but also on the acoustics between probe and TM and on the probe. Three factors determine how a given change in $Z_{ME}$ appears in $\Delta P_{\mathrm{ec}}$: (i) the distance $L$ between the probe tip and the TM, (ii) the cross-sectional area of the EC, which sets $Z_{0,\mathrm{ec}}$, and (iii) the Th\'evenin-equivalent source pressure $P_s$ and source impedance $Z_s$ of the probe. None of these were measured for the individual ears, so the matched-source model with a uniform, lossless EC of nominal area and $L = 15$~mm is an approximation. Its main consequence is that the absolute value of $C_{\mathrm{MEMR}}$, and hence the predicted attenuation of ME transmission, is uncertain. For the matched source, $\Delta P_{\mathrm{ec}}$ has a shape similar to that of the change in reflectance magnitude $\Delta|\Gamma|$ (Eq.~\ref{eq:dGamma}) when the probe is far from a pressure minimum, but it is about 2.5 times smaller, because the incident wave, which is not altered by the MEMR, is part of the recorded pressure. Interpreting the same data as $\Delta|\Gamma|$, which would be appropriate if the reflected wave could be recorded separately, therefore fits the data comparably well (RMSE 0.100 vs.\ 0.089~dB), but with $C_{\mathrm{MEMR}} = 2.33$ instead of 17.3. For the matched source, $C_{\mathrm{MEMR}}$ increases with the assumed probe-to-TM distance ($C_{\mathrm{MEMR}} \approx 10$--30 for $L = 5$--20~mm), and the RMSE profile is flat above $C_{\mathrm{MEMR}} \approx 10$ (Figure~\ref{fig:optKsc}b). Direct estimates of the reflex attenuation in humans provide an independent reference. \citet{Borg1968} compared crossed-reflex stimulus--response curves in patients with a temporary unilateral stapedius paralysis, measured during the paralysis and after recovery, and took the resulting shift as the attenuation of the reflex-eliciting tone by the ipsilateral reflex. At 500~Hz, this attenuation grew by 0.6--0.7~dB per dB above reflex threshold, reaching 12--15~dB at 20~dB above threshold, whereas a 1450~Hz tone was attenuated by only 0--6~dB. The present model with $C_{\mathrm{MEMR}} = 17.3$ predicts a stapes-velocity reduction of the same order, though somewhat larger and with a weaker frequency dependence (Section~\ref{subsec:Ksc_effect}). The reflectance interpretation ($C_{\mathrm{MEMR}} = 2.33$) predicts only about 4~dB at 0.5~kHz, which is less than the 6--7~dB that the data of \citet{Borg1968} imply already at 10~dB above threshold. The conditions differ between the two studies (pure-tone elicitors whose own transmission was measured, versus a broadband elicitor and a click probe), so this comparison does not identify the correct value, but it supports a stiffness increase considerably larger than that obtained with the reflectance interpretation. Relative comparisons within the model, such as the effects of elicitor level or of SNHL on the MEMR, are less affected by this uncertainty, because they are all expressed relative to the same calibration.
\\

A second limitation is that the calibration was based on the average response of 19 ears. The EC length, probe insertion depth, EC cross-section and residual EC volume differ between individuals and were not measured. Each ear therefore transforms the MEMR-induced change in $Z_{ME}$ differently into $\Delta P_{\mathrm{ec}}$, in particular near frequencies where the residual EC produces a pressure minimum at the probe. Averaging in dB across ears smooths out these ear-specific features. The group-mean $\Delta P_{\mathrm{ec}}$ is thus not the response of a single representative ear, and fitting one set of ME parameters to it is an approximation. The same holds for comparisons between groups: if EC geometry differs systematically between groups, for example with age or sex, part of a group difference in $\Delta P_{\mathrm{ec}}$ may reflect EC acoustics rather than differences in the MEMR.
\\

In principle, both limitations can be removed by computing $\Gamma$ for each ear before averaging. The probe is then described as a Th\'evenin source with source pressure $P_s$ and source impedance $Z_s$. These are properties of the probe system, not of the ear, and are obtained from a calibration in reference cavities of known impedance. For each ear, the click response recorded by the probe microphone, normalized to the drive signal, $H$, then gives the EC input impedance and the reflectance \citep{Keefe2016}:
\begin{equation}
    Z_{\mathrm{ec}} = Z_s\,\frac{H}{P_s - H}, \qquad \Gamma = \frac{Z_{\mathrm{ec}} - Z_{0,\mathrm{ec}}}{Z_{\mathrm{ec}} + Z_{0,\mathrm{ec}}}.
    \label{eq:thevenin}
\end{equation}
The resulting $\Delta|\Gamma|$ is independent of $L$ and of the probe, and could be compared with the ME model without assumptions about the probe or the EC. This was attempted for the present data set, using $H$ from the recordings of each ear and one set of $P_s$ and $Z_s$ from an existing calibration of the same probe type. No calibration had been recorded during the measurement sessions; the available ones were obtained months before or after the measurements, partly at a different stimulus attenuation. For nearly all ears, the resulting baseline $Z_{\mathrm{ec}}$ had a negative real part between 0.5 and 2~kHz. Because $\mathrm{Re}\{Z_{\mathrm{ec}}\}$ determines the acoustic power absorbed by the ear, it cannot be negative for a passive system (equivalently, $|\Gamma| \le 1$). This shows that the calibration did not describe the probe as it was during the measurements: $P_s$ and $Z_s$ depend on the probe, ear tip, transducer and hardware settings, and these had changed between sessions. The inversion is particularly sensitive in this frequency range, because the EC impedance is dominated by stiffness: $\mathrm{Re}\{Z_{\mathrm{ec}}\}$ is much smaller than $|\mathrm{Im}\{Z_{\mathrm{ec}}\}|$, so a phase error of only a few degrees in $P_s$ or $H$ changes its sign. The per-ear reflectance could therefore not be recovered reliably, and $\Delta P_{\mathrm{ec}}$ was modeled with the matched-source approximation instead.
\\

Future MEMR measurements intended for model calibration should therefore include a Th\'evenin calibration of the probe in a set of reference cavities at the start of each session, using the same probe stimulus, attenuation and hardware settings as the MEMR recordings, and ideally a check of this calibration at the end of the session. Together with an estimate of the EC cross-section for each ear, for example from the measured low-frequency impedance or from the EC resonance, this would allow $Z_{\mathrm{ec}}$ and $\Delta|\Gamma|$ to be computed per ear. Because $\Delta|\Gamma|$ does not depend on probe insertion depth or probe characteristics, the model could then be calibrated on per-ear reflectance changes, either averaged across ears or for each individual ear. This would reduce the uncertainty in $C_{\mathrm{MEMR}}$ and allow individual differences in MEMR strength to be separated from differences in EC acoustics.

\subsection{Comparison with previous MEMR modeling approaches}

Unlike the broadband attenuation implemented in the filterbank model of \citet{Meddis}, the present framework explicitly represents MEMR-induced changes in ME mechanics, calibrated on in-vivo EC pressure measurements, and therefore produces a predominantly low-frequency attenuation. It provides a direct mechanical pathway from AN activity, through $K_{sc}$, to ME transmission and cochlear input.

\section{Conclusion}
This study proposes a time-domain MEMR modeling framework that integrates the O’Connor and Puria (2008) ME model with the Verhulst et~al.~(2018) cochlear and AN model to simulate the MEMR as an active feedback loop. The change in stapes–cochlear stiffness ($K_{sc}$), derived from MEMR-induced EC pressure changes modeled for a probe source matched to the EC, was dynamically linked to LSR AN activity. In the model, the reflex starts shortly after the reported onset delay of approximately 10~ms and becomes faster with increasing level, qualitatively in line with measurements. The time to maximum contraction agrees with the reported 100~ms or more at 70~dB~SPL, but is shorter than reported at 80 and 90~dB~SPL. The model further predicts effects of HL on MEMR thresholds and growth behavior. To our knowledge, this is the first published model framework to couple AN activity of a cochlear TL model directly to ME mechanics, providing a physiologically grounded framework for studying MEMR-mediated auditory processing in both normal and impaired hearing conditions.

\section*{Acknowledgements}
This work was supported by the Research Foundation -- Flanders (FWO) project Audimod (G068621N) and by the European Research Council (ERC) under the European Union's Horizon Europe research and innovation programme (ERC grant In Silico Ears, grant agreement No.~101232287). Funded by the European Union. Views and opinions expressed are, however, those of the author(s) only and do not necessarily reflect those of the European Union or the European Research Council Executive Agency. Neither the European Union nor the granting authority can be held responsible for them.

\appendix
\makeatletter\@addtoreset{table}{section}\@addtoreset{figure}{section}\makeatother
\clearpage

\section{Cochlear, IHC and AN model parameters}\label{app:coch_params}
Tables~\ref{table:coch_params} and~\ref{table:ihc_an_params} list the parameters of the cochlear TL model and of the IHC and AN models (Section~\ref{subsec:coch_AN}). All values are those of the publicly available implementation of \citet{verhulstcomputational2018}, except for the ANF distribution, which follows \citet{KeshishzadehPhD2021}, and the forward ME filter, which is replaced by the ME model. The ME model parameters are listed in Table~\ref{table:puria_param}.

\begin{table}[ht]
\centering
\small
\begin{tabular}{@{}lll@{}}
\toprule
\textbf{Symbol} & \textbf{Description} & \textbf{Value} \\
\midrule
\multicolumn{3}{@{}l}{\textit{Cochlear mechanics (TL model)}} \\
$N$ & Number of cochlear sections & 1000 \\
$N_{\mathrm{CF}}$ & Number of IHC/AN channels & 401 (\SIrange{112}{12000}{\hertz}) \\
$f_s$ & Sampling frequency & \SI{100}{\kilo\hertz} \\
$L_{\mathrm{coch}}$ & Cochlear length & \SI{35}{\milli\metre} \\
$L_{\mathrm{BM}}$ & BM length (cochlear length minus helicotrema) & \SI{34}{\milli\metre} \\
$b$ & BM width & \SI{1}{\milli\metre} \\
$h$ & Scala height & \SI{1}{\milli\metre} \\
$\rho$ & Density of cochlear fluids & \SI{1000}{\kilogram\per\metre\cubed} \\
$A,\ a,\ k$ & Greenwood map, $\mathrm{CF}(x) = A\,10^{-a x} - k$ & \SI{20682}{\hertz}, \SI{61.765}{\per\metre}, \SI{140.6}{\hertz} \\
$N_{\mathrm{Z}}$ & Zweig scaling parameter & 1.5 \\
$M_{s0}$ & Longitudinal acoustic mass, $2\rho/(b\,h)$ & \SI{2.0e9}{\kilogram\per\metre^{5}} \\
$M_{p0}$ & Transverse acoustic mass, $M_{s0}\,l^2/(4N_{\mathrm{Z}})^2$, $l = 1/(2.303\,a)$ & \SI{2.75e3}{\kilogram\per\metre\cubed} \\
$c$ & Constant in Eq.~\ref{eq:6} & 120.9 \\
$\alpha^*_{0}$ & Starting pole (NH), from base to apex & 0.037--0.156 \\
$\alpha^*_{\mathrm{sat}}$ & Saturating pole & 0.31 \\
-- & Compression slope & \SI{0.4}{\deci\bel\per\deci\bel} \\
-- & BM irregularities & off \\
$A_{\mathrm{st}}$ & Stapes footplate area (cochlear model) & \SI{3}{\milli\metre\squared} \\
$R_{ME}$ & ME resistance (cochlear model), $\approx Z_0$ & \SI{3.045e11}{\kilogram\per\second\per\metre^{4}} \\
-- & Reverse ME filter & 1st-order Butterworth, \SIrange{0.6}{4}{\kilo\hertz}, no gain \\
\bottomrule
\end{tabular}
\caption{Parameters of the cochlear TL model.}
\label{table:coch_params}
\end{table}

\begin{table}[ht]
\centering
\small
\begin{tabular}{@{}lll@{}}
\toprule
\textbf{Symbol} & \textbf{Description} & \textbf{Value} \\
\midrule
\multicolumn{3}{@{}l}{\textit{IHC transduction \citep{altoe2018effect}}} \\
$d_{IHCcilia}/v_{BM}$ & BM velocity to cilia deflection & \SI{0.118}{\second} \\
$C_m$ & Membrane capacitance & \SI{12.5}{\pico\farad} \\
$G_{\mathrm{MET}}$ & Maximal MET conductance & \SI{30}{\nano\siemens} \\
$x_0,\ s_0,\ s_1$ & MET Boltzmann parameters & \SI{20}{\nano\metre}, \SI{48}{\nano\metre}, \SI{16}{\nano\metre} \\
$\tau_{\mathrm{MET}}$ & MET activation time constant & \SI{50}{\micro\second} \\
$E_P$ & Endocochlear potential & \SI{90}{\milli\volt} \\
$G_{K,f},\ G_{K,s}$ & Fast and slow K$^+$ conductances & \SI{230}{\nano\siemens} each \\
$E_{K,f},\ E_{K,s}$ & Fast and slow K$^+$ reversal potentials & \SI{-71}{\milli\volt}, \SI{-78}{\milli\volt} \\
$V_{K,1/2},\ s_K$ & K$^+$ half-activation potential and slope & \SI{-31}{\milli\volt}, \SI{10.5}{\milli\volt} \\
$\tau_{K,f},\ \tau_{K,s}$ & Fast and slow K$^+$ activation time constants & \SI{0.3}{\milli\second}, \SI{8}{\milli\second} \\
$V_{\mathrm{rest}}$ & IHC resting potential & \SI{-57.03}{\milli\volt} \\[4pt]
\multicolumn{3}{@{}l}{\textit{AN synapse and fibers}} \\
$s$ & Voltage sensitivity of exocytosis & \SI{1.5}{\milli\volt} \\
$\tau_{\mathrm{Ca}}$ & Ca$^{2+}$ activation time constant & \SI{0.2}{\milli\second} \\
$k_{\mathrm{SR}}$ & Spontaneous rate (LSR/MSR/HSR) & 1 / 10 / 68.5~spikes/s \\
$k_{\mathrm{max}}$ & Peak exocytosis rate (LSR/MSR/HSR) & 800 / 1000 / 3000~spikes/s \\
$N_{\mathrm{RRP}}$ & Maximum size of the RRP & 14 vesicles \\
$N_{\mathrm{RP}}$ & Maximum size of the RP & 60 vesicles \\
$\alpha_{\mathrm{q}}$ & Maximal RRP replenishment rate & 700 vesicles/s \\
$\alpha_{\mathrm{l}}$ & Maximal RP replenishment rate & 220 vesicles/s \\
$t_a$ & Absolute and relative refractory time constant & \SI{0.6}{\milli\second} \\
-- & ANFs per section (total) & 15--18.6 (Figure~\ref{fig:ANF_dist}) \\
-- & Fiber-type proportions (HSR/MSR/LSR) & 60 / 25 / 15\% \\
\bottomrule
\end{tabular}
\caption{Parameters of the IHC and AN models.}
\label{table:ihc_an_params}
\end{table}
\FloatBarrier

\section{Extra calculations}\label{app:extra}
\subsection{Estimation of $C_{\mathrm{MEMR}}$}\label{app:calculations}
We estimated a single stiffness scale factor \(C_{\mathrm{MEMR}}\) for a 90~dB~SPL elicitor by minimizing a weighted least-squares error between the modeled and measured MEMR-induced changes in EC pressure in dB over \(f\in[500,2000]\) Hz. ME parameters were set to the baseline values shown in Table~\ref{table:puria_param} \citep{OConnorPuria2008MiddleEarModelParams}. $K_{sc}$ was varied by multiplying with a scalar value \(K_{sc}=C_{\mathrm{MEMR}}\,K_{sc0}\) in order to minimize the error function. Since we aimed to capture the MEMR dynamics, the model difference is measured relative to the baseline \(C_{\mathrm{MEMR}}=1\) where no MEMR elicitor is presented. 
\begin{equation}
\Delta M_{\text{model}}(f;C_{\mathrm{MEMR}})=20\log_{10}\!\big|1+\Gamma(f;C_{\mathrm{MEMR}})\,e^{-2jkL}\big|-20\log_{10}\!\big|1+\Gamma(f;1)\,e^{-2jkL}\big|,
\end{equation}
with \(\Gamma\) the reflectance at the TM (Eq.~\ref{eq:ec_tm}), \(k = 2\pi f/c\) and \(L = 15\)~mm (Eq.~\ref{eq:dPec_gamma}), and target \(\Delta M_{\text{data}}(f)\), the measured \(\Delta P_{\mathrm{ec}}\). The objective (cost) function $J$ is the weighted RMSE:
\begin{equation}
J(C_{\mathrm{MEMR}})=\sqrt{\frac{1}{N}\sum_{i=1}^{N} w_i\Big(\Delta M_{\text{model}}(f_i;C_{\mathrm{MEMR}})-\Delta M_{\text{data}}(f_i)\Big)^2 }.
\end{equation}

\subsection{Frequency weighting}\label{app:weighting}
We emphasize \(605\)–\(1270\) Hz (approximately the observed peaks and troughs in the measurements) using a raised-cosine plateau of gain \(b=4\) with smooth \(\pm 200\) Hz transitions:
\begin{equation}
w(f)=
\begin{cases}
1, & f<f_{\mathrm{lo}}-t,\\[2pt]
1+\dfrac{(b-1)}{2}\!\left[1-\cos\!\Big(\pi\dfrac{f-(f_{\mathrm{lo}}-t)}{t}\Big)\right], & f\in[f_{\mathrm{lo}}-t,f_{\mathrm{lo}}),\\[8pt]
b, & f\in[f_{\mathrm{lo}},f_{\mathrm{hi}}],\\[4pt]
1+\dfrac{(b-1)}{2}\!\left[1+\cos\!\Big(\pi\dfrac{f-f_{\mathrm{hi}}}{t}\Big)\right], & f\in(f_{\mathrm{hi}},f_{\mathrm{hi}}+t],\\[8pt]
1, & f>f_{\mathrm{hi}}+t,
\end{cases}
\quad
\begin{aligned}
&f_{\mathrm{lo}}=605~\text{Hz},\\
&f_{\mathrm{hi}}=1270~\text{Hz},\\
&t=200~\text{Hz}.
\end{aligned}
\end{equation}
Weights are normalized to unit mean, \(w_i \leftarrow w(f_i)\cdot \dfrac{N}{\sum_j w(f_j)}\), so \(J\) is interpretable as a weighted RMSE in dB.


\subsection{ME filter in state-space form}\label{app:ssf}
The ME cascade maps the umbo pressure $u = P_u$ (Pa) to the stapes velocity $V_{st}$ (m/s).
The cascade consists of three transfer functions in series,
\begin{equation}
  V_{st}(s) = \frac{1}{A_{tm}N_{LR}}\;
  Y_{sc}(s)\,A_2(s)\,A_1(s)\,P_{u}(s),
\end{equation}
where $A_1(s)$ and $A_2(s)$ are the two impedance dividers (malleus and incus
branches) and $Y_{sc}(s) = 1/Z_{sc}(s)$ is the stapes--cochlear admittance. The
signal flows through $A_1$ first, then $A_2$, then $Y_{sc}$.
The factor $1/(A_{tm}N_{LR})$ is a geometry (transformer) scaling applied to the output.
The MEMR factor ($C_{MEMR}$) scales the stiffness
$K_{sc}$ and therefore changes the coefficients of these transfer functions.

\paragraph{Continuous-time cascade}
Each block $i \in \{1,2,\mathrm{sc}\}$ is converted to a minimal-form
state-space model $(\mathbf{A}_i,\mathbf{B}_i,\mathbf{C}_i,D_i)$
(\texttt{scipy.signal.tf2ss}) with $n_i$ states. Connecting the blocks in series
($u \rightarrow y_1 \rightarrow y_2 \rightarrow y$) gives a single system
with state $\mathbf{x} = [\mathbf{x}_1^\top,\mathbf{x}_2^\top,\mathbf{x}_{sc}^\top]^\top
\in \mathbb{R}^{n}$, $n = n_1 + n_2 + n_{sc}$:
\begin{align}
  \dot{\mathbf{x}}_1 &= \mathbf{A}_1\mathbf{x}_1 + \mathbf{B}_1 u, \\
  \dot{\mathbf{x}}_2 &= \mathbf{A}_2\mathbf{x}_2
      + \mathbf{B}_2\left(\mathbf{C}_1\mathbf{x}_1 + D_1 u\right), \\
  \dot{\mathbf{x}}_{sc} &= \mathbf{A}_{sc}\mathbf{x}_{sc}
      + \mathbf{B}_{sc}\left(\mathbf{C}_2\mathbf{x}_2
      + D_2\left(\mathbf{C}_1\mathbf{x}_1 + D_1 u\right)\right), \\
  y &= \mathbf{C}_{sc}\mathbf{x}_{sc}
      + D_{sc}\left(\mathbf{C}_2\mathbf{x}_2
      + D_2\left(\mathbf{C}_1\mathbf{x}_1 + D_1 u\right)\right).
\end{align}
In compact form, $\dot{\mathbf{x}} = \mathbf{A}\mathbf{x} + \mathbf{B}u$ and
$y = \mathbf{C}\mathbf{x} + Du$, with
\begin{equation}
  \mathbf{A} =
  \begin{bmatrix}
    \mathbf{A}_1 & \mathbf{0} & \mathbf{0} \\
    \mathbf{B}_2\mathbf{C}_1 & \mathbf{A}_2 & \mathbf{0} \\
    \mathbf{B}_{sc}D_2\mathbf{C}_1 & \mathbf{B}_{sc}\mathbf{C}_2 & \mathbf{A}_{sc}
  \end{bmatrix},
  \qquad
  \mathbf{B} =
  \begin{bmatrix}
    \mathbf{B}_1 \\ \mathbf{B}_2 D_1 \\ \mathbf{B}_{sc} D_2 D_1
  \end{bmatrix},
\end{equation}
\begin{equation}
  \mathbf{C} =
  \begin{bmatrix}
    D_{sc}D_2\mathbf{C}_1 & D_{sc}\mathbf{C}_2 & \mathbf{C}_{sc}
  \end{bmatrix},
  \qquad
  D = D_{sc}D_2D_1 .
\end{equation}

\paragraph{Discretization}
With sampling period $T = 1/f_s$, the system is discretized with the bilinear
(Tustin) transform (\texttt{scipy.signal.cont2discrete}, $\alpha = 1/2$):
\begin{align}
  \mathbf{A}_d &= \left(\mathbf{I} - \tfrac{T}{2}\mathbf{A}\right)^{-1}
                  \left(\mathbf{I} + \tfrac{T}{2}\mathbf{A}\right), &
  \mathbf{B}_d &= \left(\mathbf{I} - \tfrac{T}{2}\mathbf{A}\right)^{-1} T\,\mathbf{B}, \\
  \mathbf{C}_d &= \mathbf{C}\left(\mathbf{I} - \tfrac{T}{2}\mathbf{A}\right)^{-1}, &
  D_d &= D + \tfrac{T}{2}\,\mathbf{C}\,\mathbf{B}_d .
\end{align}
The discrete transfer function
$H_d(z) = \mathbf{C}_d(z\mathbf{I} - \mathbf{A}_d)^{-1}\mathbf{B}_d + D_d$
equals $H(s)$ evaluated at $s = \tfrac{2}{T}\tfrac{z-1}{z+1}$.

\paragraph{Sample-by-sample recursion}
The filter is run one sample at a time inside the cochlear time-stepping loop.
For every input sample $u[k] = P_{u}[k]$,
\begin{align}
  y[k]        &= \mathbf{C}_d\,\mathbf{x}[k] + D_d\,u[k], \\
  \mathbf{x}[k+1] &= \mathbf{A}_d\,\mathbf{x}[k] + \mathbf{B}_d\,u[k], \\
  V_{st}[k]   &= \frac{1}{A_{tm}N_{LR}}\,y[k].
\end{align}
The output is computed from the current state before the state is updated,
so $\mathbf{x}[k]$ summarizes all previous inputs. The state vector is
initialized to $\mathbf{x}[0] = \mathbf{0}$ and stored in the model object
between calls; it is the only quantity carried over from one time step to the
next. At the first step three input samples are processed together, and at
every later step a single new sample is processed.
The matrices $\mathbf{A}_d,\mathbf{B}_d,\mathbf{C}_d,D_d$ are rebuilt at each
call from the current $k_{sc}$, so the MEMR can change the filter
while the state $\mathbf{x}[k]$ is carried over unchanged.

\clearpage
\section{Supplementary material}\label{app:supp}
\subsection{EC pressure change up to 10~kHz}\label{app:supp_10k}
\begin{figure}[h!]
  \centering
  \includegraphics[scale=0.3]{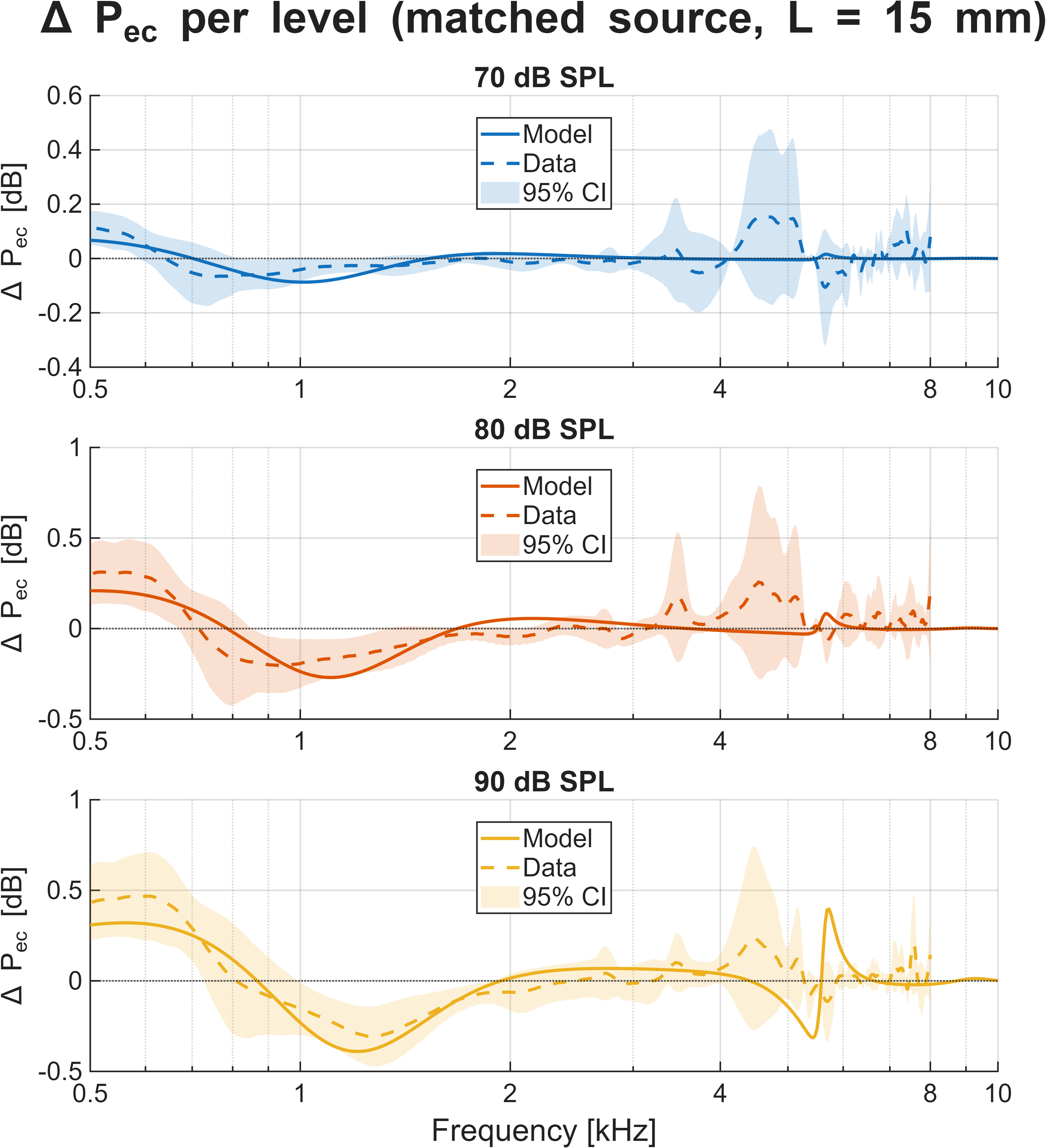}
  \caption{Simulated and measured change in EC pressure ($\Delta P_{\mathrm{ec}}$, dB) for the broadband noise MEMR elicitor at 70, 80, and 90~dB~SPL, as in Figure~\ref{fig:MEMR_refl_level} but with the frequency axis extended to 10~kHz. Simulations assume a probe source matched to the EC and a probe-to-TM distance of 15~mm (Eq.~\ref{eq:dPec_gamma}); the sharp feature around 5.5~kHz lies near the pressure minimum at the probe ($c/4L \approx 5.7$~kHz). The measured data (available up to 8~kHz) are the average of a young NH group of 19 individuals with the 95\% confidence interval \citep{Devolder2026MEMR}.}
  \label{fig:MEMR_refl_level_10k}
\end{figure}

Figure~\ref{fig:MEMR_refl_level_10k} shows the same simulated and measured $\Delta P_{\mathrm{ec}}$ as Figure~\ref{fig:MEMR_refl_level}, but over an extended frequency range up to 10~kHz (measured data up to 8~kHz). Above 4~kHz, the simulated $\Delta P_{\mathrm{ec}}$ shows a sharp minimum followed by a maximum around 5.4--5.7~kHz, close to the frequency of the pressure minimum at the probe ($c/4L \approx 5.7$~kHz for $L = 15$~mm). At 90~dB~SPL, this feature reaches $-0.32$~dB at 5.4~kHz and $+0.40$~dB at 5.7~kHz; at 80~dB~SPL it is much smaller (up to $+0.08$~dB), and at 70~dB~SPL it is negligible. The MEMR-induced change in reflectance itself remains below 0.07~dB above 4~kHz at all three levels, so that this feature results from the probe position rather than from a high-frequency change in ME impedance (Section~\ref{subsec:memr-reflections}). The measured spectra show irregular peaks at lower frequencies (around 3.5 and 4.5~kHz) and fluctuations above 5~kHz, with wide confidence intervals.

\end{document}